\documentclass[a4paper,11pt]{article}
\pdfoutput=1
\usepackage{jheppub}
\usepackage{amsmath,amssymb}
\usepackage{booktabs}
\newcommand{\dd}{\mathrm{d}}
\newcommand{\re}{\operatorname{Re}}
\newcommand{\im}{\operatorname{Im}}
\newcommand{\Zp}{Z_+}
\newcommand{\ts}{\tilde s}

\title{High-overtone Dirac quasinormal modes probe Kasner transitions and complex singularities}

\author[a]{Xiao-Long Liu}
\author[b]{and Zi-Qing Xiao}

\affiliation[a]{Department of Physics, Lehigh University,\\16 Memorial Drive East, Bethlehem, PA 18015, USA}
\affiliation[b]{International Centre for Theoretical Physics Asia-Pacific (ICTP-AP),\\University of Chinese Academy of Sciences, Beijing 100190, China}

\emailAdd{xila25@lehigh.edu}
\emailAdd{xiaoziqing24@mails.ucas.ac.cn}

\abstract{We investigate how the high-overtone quasinormal modes of a Dirac field encode the interior geometry of asymptotically anti-de Sitter black branes, including transitions between Kasner epochs. The mass and momentum of the Dirac field probe two distinct geometric quantities: the proper time to the singularity and the transverse optical distance, respectively. When scattering from the Kasner singularity dominates, the high-overtone frequencies exhibit a logarithmic departure from an evenly spaced spectrum. The logarithmic coefficients in the mass and momentum channels determine the two Kasner exponents independently, without imposing a Kasner relation. At small charge, a transition between two Kasner epochs produces a spectral crossover at a frequency set by the optical distance from the transition region to the singularity. Within the crossover, the spectral response can receive contributions from both the spacelike singularity and additional branch points of the analytically continued geometry. As a result, the effective exponent inferred from the spectrum can exceed its local geometric counterpart at every depth in the real interior. In a five-dimensional black brane with two charges, the optical distance from the boundary to a singularity off the real radial axis sets the asymptotic spacing of a family of overtones. These results demonstrate that resolving a Kasner transition spectrally does not, in general, amount to reconstructing the local geometry of the black hole interior.}

\keywords{AdS-CFT Correspondence, Black Holes, Spacetime Singularities}

\begin{document}
\maketitle
\flushbottom

\section{Introduction}
\label{sec:intro}

Although the singularity of a black brane cannot send a signal to the boundary, thermal one-point functions of heavy operators can encode the proper time from the horizon to the singularity~\cite{Grinberg:2020fdj,David:2022nfn,Singhi:2024sdr}. Other boundary observables carry related information: analytically continued thermal two-point functions are sensitive to geodesics that approach the singularity~\cite{Kraus:2002iv,Fidkowski:2003nf,Festuccia:2005pi,Grozdanov:2026cut}, at large real frequency their exponentially small part is governed by null geodesics that bounce off it~\cite{Afkhami-Jeddi:2025wra,Jia:2025jbi,Jia:2026ryl}, and the thermal operator product expansion carries similar data~\cite{Ceplak:2024bja,Ceplak:2025dds,Ceplak:2026ard}. A proper time, however, is a single number. Can boundary observables also tell how the spatial scales in different directions change during this time?

In many charged or hairy black branes, the geometry close to the singularity is described by a Kasner metric~\cite{Frenkel:2020ysx,Hartnoll:2020rwq,Hartnoll:2020fhc,Liu:2021hap,Arean:2024pzo,Caceres:2024edr},
\begin{equation}
\dd s^2\simeq-\dd\tau^2+c_t^2\tau^{2p_t}\dd t^2+c_x^2\tau^{2p_i}\dd\vec x_\perp^{\,2}\,.
\label{eq:kasner}
\end{equation}
Here $\tau$ is the proper time remaining before the singularity, and $p_t$ and $p_i$ specify how the scale factors change as $\tau\to0$. The coordinate $t$ is spacelike inside the horizon. A region in which these exponents are approximately constant is called a Kasner epoch. An interior can pass through several such epochs as it approaches the singularity, with transitions or inversions between them~\cite{Hartnoll:2020fhc}. Recovering the exponents of one epoch and determining how the geometry changes between epochs are therefore distinct questions. Both go beyond measuring a total time or distance through the interior.

Quasinormal modes (QNMs), the poles of retarded boundary correlation functions~\cite{Birmingham:2001pj,Starinets:2002br,Nunez:2003eq,Berti:2009kk}, offer one way to address both questions. Their frequencies are fixed by a boundary-value problem outside the horizon, yet the high overtones provide access to some of these local geometric data. The asymptotic analysis of high overtones has used the singular points of the analytically continued radial equation~\cite{Motl:2003cd,Andersson:2003fh,Natario:2004jd,Cardoso:2004up,Daghigh:2005ph,Ghosh:2005aq}, with perturbative corrections computed by Musiri, Ness and Siopsis~\cite{Musiri:2005ev}. The large-overtone asymptotics are tied to the singularity and to the thermal operator product expansion~\cite{Dodelson:2023vrw,Arnaudo:2026axe,Arnaudo:2026tcy,Jia:2026qvp}. Recently, Hartnoll and Zhiboedov showed that scalar QNMs of AdS black branes encode the Kasner exponents near the singularity~\cite{Hartnoll:2026vhu}. In a number of AdS black hole backgrounds, the leading overtone spacing is determined by the complex optical distance $\Zp$ from the boundary to the spacelike singularity~\cite{Cardoso:2003cj,Musiri:2003rs,Festuccia:2005pi,Amado:2008hw}. The dependence of the overtone frequencies on the spatial momentum contains a subleading term proportional to a fractional power of the overtone number, $n^{-2(1-p_i)/(1-p_t)}$. The mass dependence supplies a second combination, $2/(1-p_t)$~\cite{Hartnoll:2026vhu}, allowing the two Kasner exponents to be extracted independently~\cite{Xiao:2026pir}. Related interior data have also been obtained from QNMs of quantum-corrected black holes and analytic Einstein--Maxwell--dilaton backgrounds~\cite{Coviello:2026tol,Coviello:2026hdc,Shi:2026cfq}, and from cavity modes of asymptotically flat and de Sitter black holes~\cite{Grozdanov:2026lnc,Saha:2026ows}. These results complement the extraction of Kasner data from the thermal operator product expansion and from the strength of the singularity associated with bouncing geodesics~\cite{Ceplak:2026ard,Oh:2026dky}.

For an interior with a transition between two Kasner epochs, however, the relation between the spectrum and the geometry is less direct. Hartnoll and Zhiboedov found that an effective exponent extracted from the scalar momentum response approaches the values associated with the two epochs, but develops a non-monotonic, ``cardiogram-like'' structure between them, with a peak above the value of the final epoch~\cite{Hartnoll:2026vhu,Bini:2008qg}. They also related the overtone number at which a transition is resolved to its depth in the interior. For the spectrum, the question raised above becomes concrete at this peak: does it correspond to the local scaling of the real interior at some depth? More generally, must a non-monotonic spectral response reflect a non-monotonic change of the interior, or can it arise from the analytic structure of the radial problem?

We address this question with a neutral, minimally coupled Dirac field, for a simple reason. After a standard rescaling, its radial equation in the tortoise coordinate is free when both the mass and the momentum vanish. The singularity then produces no scattering, a property noted in the Schwarzschild-AdS analysis of Arnold and Szepietowski~\cite{Arnold:2013gka}, whereas a scalar is reflected already at leading order~\cite{Hartnoll:2026vhu}. The first non-zero scattering contributions are generated by the momentum and the mass, which act as weak couplings at high overtones even when the momentum is not small compared with the temperature. We call the cases with vanishing mass and with vanishing momentum the momentum and mass channels, respectively. To first order, the two channels involve two geometric quantities: the transverse optical length and the proper time to the singularity. Viewed as functions of the tortoise coordinate, these quantities describe how the interior geometry changes with optical depth; we refer to them as interior clocks.

Their contribution to the quantization condition is a Laplace transform along a contour. In the momentum channel the quantization condition of the high overtones becomes
\begin{equation}
y_n=n+\frac{\chi}{2\pi}+\frac{i}{2\pi}\ln\!\Big[k\int_\Gamma e^{2i\omega_n(x-x_s)}\,\dd\ell_\perp\Big]+\dots\,,\qquad y_n=\frac{\omega_n\Zp}{\pi}\,,
\label{eq:introQC}
\end{equation}
where $k$ is the momentum, $\ell_\perp$ the transverse optical length, $x$ the tortoise coordinate, $x_s=\Zp$ its value at the singularity, $\Gamma$ a contour around the singular region in the complex $x$-plane and $\chi$ the boundary condition at the AdS boundary. The first-order reflection from the interior is thus the Laplace--Stieltjes transform of the clock with respect to the optical depth, evaluated along $\Gamma$ at the complex frequency $-2i\omega_n$, and it enters the quantization condition logarithmically. The mass channel gives the same transform of the proper time. The coupling enters inside the logarithm at first order, so that the Dirac spectrum carries the transform directly rather than through derivatives with respect to the coupling. The contour follows from analytic continuation of the exterior boundary-value problem. Matching the region near the singularity to the boundary relies on the topology of anti-Stokes lines assumed by Hartnoll and Zhiboedov~\cite{Hartnoll:2026vhu}, which we verify in one exact background. This representation makes it possible to distinguish the contribution of the spacelike singularity from those of other singular points of the continued geometry, such as complex zeros of metric functions.

We summarize our main results below, together with their scalar counterparts where these exist.

When the singularity generates the leading reflection, the two Dirac channels of a single Kasner epoch determine both Kasner exponents without imposing a Kasner relation between them. For a single epoch the clocks are power laws near the singularity, and their transforms can be evaluated explicitly. The scaled overtones $\omega_n\Zp/\pi$ contain logarithmic terms whose coefficients measure $(1-p_i)/(1-p_t)$ in the momentum channel and $1/(1-p_t)$ in the mass channel. This is the Dirac counterpart of the scalar results of refs.~\cite{Hartnoll:2026vhu,Xiao:2026pir}. The Schwarzschild-AdS limit reproduces the known fermionic asymptotics~\cite{Arnold:2013gka}. We also test the result against numerically computed QNMs in exact Einstein-scalar backgrounds with different Kasner exponents (section~\ref{sec:single}).

Across a transition between two Kasner epochs, the transforms reduce to crossover functions, which describe the full transition. They arise in the double-scaling limit of small charge and high overtone number introduced in ref.~\cite{Hartnoll:2026vhu}. In this limit zeros of a metric function that lie off the real interior approach the singularity, and the contour encloses the whole cluster of singular points. After rescaling the frequency, the crossover functions are independent of the charge within each model, as are the scalar spectra of ref.~\cite{Hartnoll:2026vhu}. We obtain them for the Einstein--Maxwell--dilaton brane in which that work found the cardiogram-like structure and for one-charge black branes of four- and five-dimensional gauged supergravity. Supplemented by a numerical solution of the scattering problem near the singularity, they reproduce the exact QNMs at small charge (section~\ref{sec:transitions}).

\begin{figure}[t]
\centering
\includegraphics[width=\linewidth]{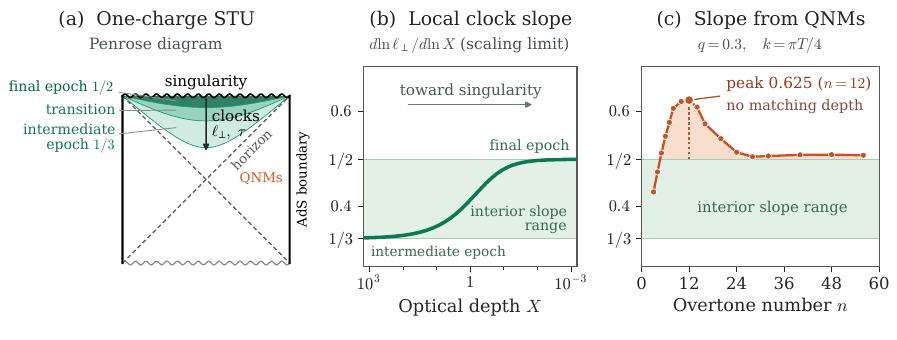}
\caption{A Kasner transition in the five-dimensional one-charge STU black brane. (a) The intermediate Kasner epoch has transverse-clock slope $1/3$. In the final epoch, next to the singularity, the slope is $1/2$. (b) In the double-scaling limit, the local slope $\dd\ln\ell_\perp/\dd\ln X$ increases monotonically between these values as the remaining optical depth $X$ decreases. The green band marks the interior slope range of the double-scaling limit in both plots. (c) Dots give the effective exponent $a_{\rm eff}$ inferred from the exterior Dirac quasinormal modes at $q=0.3$, $m=0$ and $k=\pi T/4$. Each value uses the centred difference of the boundary-corrected damping term described after eq.~\eqref{eq:aeff}. The line connects the sampled values in order of overtone number $n$. Orange shading shows the excess above $1/2$. The dashed segment marks the largest sampled excess, about $0.125$ at $n=12$. The spectral slope there is $0.625$, higher than the local slope at any depth in (b). By $n=56$ it has fallen to $0.508$. At the charge of (c) the exact clock obeys the same bound: by eq.~\eqref{eq:stu}, $\dd(x-x_s)/\dd\ell_\perp$ is a convex function of $\ell_\perp$ that vanishes at the singularity, so that $x-x_s\le\frac12\ell_\perp\,\dd(x-x_s)/\dd\ell_\perp$ and the local slope never exceeds $\frac12$; it falls to zero at the horizon.}
\label{fig:overview}
\end{figure}

The effective exponent read from the spectrum can exceed the local Kasner exponent of the clock at every depth of the real interior. In the double-scaling limit, the local Kasner exponent changes monotonically along the real interior in the three one-charge backgrounds, while the effective exponent of the spectrum is non-monotonic. In the five-dimensional one-charge brane at finite charge, the effective exponent reaches $0.625$, although the local Kasner exponent never exceeds $1/2$ (figure~\ref{fig:overview}). Part of this behaviour is already present in the contribution from the spacelike singularity, because the corrections to a Kasner power law acquire phases at complex frequency. In the five-dimensional one-charge models, an additional contribution from a complex singular point accounts for most of the overshoot above the final exponent (section~\ref{sec:branch}). We determine its amplitude and its exponential dependence on frequency, and show that in the Einstein--Maxwell--dilaton brane the same point, amplified by the estimator of Hartnoll and Zhiboedov, accounts for most of the overshoot of the scalar cardiogram (section~\ref{sec:scalar}). Thus a non-monotonic spectral response does not by itself imply a non-monotonic evolution of the interior geometry.

In a two-charge brane of five-dimensional gauged supergravity, a complex singular point, rather than the spacelike singularity, eventually controls the spacing of both Dirac channels. The role of complex singular points in asymptotic QNMs is familiar from monodromy analyses~\cite{Lan:2022qbb}, and a remote singular point can add a term exponential in the frequency to the scalar spectrum~\cite{Xiao:2026pir}. Complex structure also controls the high overtones of regular black holes~\cite{Chen:2026efa,DellaRocca:2026vmu}, and at the causal threshold of an analytic Einstein--Maxwell--dilaton family the optical distance to a zero of a metric function sets the spacing of scalar overtones~\cite{Shi:2026cfq}. In the two-charge brane, the contribution of a zero of a harmonic function of the background grows relative to that of the spacelike singularity along the relevant asymptotic frequency direction. The spacing becomes $\pi/Z_*$, where $Z_*$ is the complex optical distance to the zero, instead of the value $\pi/\Zp$ set by the singularity in the one-charge branes. This occurs for all charge ratios examined, and we argue that it persists for arbitrarily small ratios, so the limits of small charge ratio and high overtone number do not commute. The zero thus acts as a mirror: the associated boundary time, $2Z_*$, has a smaller imaginary part than that of the null geodesic bouncing off the singularity~\cite{Fidkowski:2003nf,Festuccia:2005pi}. The corresponding spacing in the stress-tensor channel was obtained in the concurrent work~\cite{Oh:2026qcm}. In the Dirac momentum channel of this brane, the singularity itself does not reflect the field, because its final Kasner epoch is conformally flat and the clock is analytic there. This example shows why increasing the overtone number need not make the spectrum predominantly sensitive to the final Kasner epoch (section~\ref{sec:twocharge}).

These results clarify what the spectrum can and cannot reconstruct. At first order in the couplings, the Dirac overtones probe the singular structure of the two clocks along the contour selected by the exterior problem. For a single Kasner epoch this gives the two exponents. Within a family of backgrounds that share one crossover function, a momentum-channel spectrum that resolves a transition also determines its optical depth and the normalization of the clock, once the scattering near the singularity is included (section~\ref{sec:params}). For the scalar, Hartnoll and Zhiboedov related this depth to the overtone number at which the transition is resolved. Without additional input, however, the first-order transform does not uniquely determine the full profile of the clock on the real interior, since additions to the clock that are analytic in the region enclosed by the contour, and whose contribution decays at its ends, leave it unchanged (section~\ref{sec:nomodel}).

Figure~\ref{fig:overview} gives an overview of these results. The paper is organized as follows. Section~\ref{sec:dirac} introduces the Dirac problem, derives the integral representation of the quantization condition and applies it to a single Kasner epoch. Section~\ref{sec:transitions} studies transitions in branes with one charge and the origin of the non-monotonic spectral response. Section~\ref{sec:twocharge} discusses the two-charge brane, and section~\ref{sec:inverse} examines what the spectrum determines about the interior. We conclude in section~\ref{sec:discussion}. The appendices contain the exterior modes and single-epoch benchmarks, the tests of the contour and of the local scattering problem, the two-charge spectra and the robustness of the parameter fits.

\section{Dirac clocks and the single-epoch limit}
\label{sec:dirac}

This section builds the tools used in the rest of the paper and applies them to a single Kasner epoch. Section~\ref{sec:radial} reduces the Dirac equation on a planar black brane to a radial equation, shows that the massless field at zero momentum is transparent, that is, not scattered by the geometry, and identifies the two clocks through which momentum and mass see the interior. Section~\ref{sec:QC} derives the quantization condition of the high overtones to first order in momentum and mass, and section~\ref{sec:single} shows that for a single Kasner epoch the two channels give both Kasner exponents.

\subsection{The radial equation and the two clocks}
\label{sec:radial}

We consider planar black branes in $D=4$ or $5$ bulk dimensions with metric
\begin{equation}
\dd s^2=g_{tt}(r)\,\dd t^2+g_{rr}(r)\,\dd r^2+g_\perp(r)\,\dd\vec x_\perp^{\,2}\,,\qquad\vec x_\perp\in\mathbb R^{D-2}\,,
\label{eq:metric}
\end{equation}
asymptotic to AdS with unit radius. The radial coordinate runs from the boundary through the horizon, where $g_{tt}$ has a simple zero, to a spacelike singularity; outside the horizon $g_{tt}<0<g_{rr}$, inside it the signs are reversed and $r$ is a time. We take $r=0$ at the boundary and $r$ increasing inwards; for backgrounds given in another radial coordinate, as in sections~\ref{sec:single}, \ref{sec:transitions} and~\ref{sec:twocharge}, the integrals in $r$ run between the corresponding ends, and the falloff $r^m$ of eq.~\eqref{eq:bcs} is read in the distance from the boundary. The tortoise coordinate $x$ and two further radial lengths are defined by
\begin{equation}
\dd x=\sqrt{\frac{g_{rr}}{-g_{tt}}}\;\dd r\,,\qquad\dd\ell_\perp=\sqrt{\frac{g_{rr}}{g_\perp}}\;\dd r\,,\qquad\dd\tau=\sqrt{g_{rr}}\;\dd r\,,
\label{eq:clocks}
\end{equation}
with $x=0$ at the boundary and $x\to+\infty$ at the horizon. Continued around the simple pole of $\dd x/\dd r$ at the horizon, $x$ acquires the imaginary part $1/4T$, with $T$ the temperature, and stays on the line $\im x=1/4T$ until it reaches the singularity at $x_s=\Zp$. We call this segment of the complex $x$-plane, the image of the real interior, the Lorentzian section; on it $x-x_s$ is real and positive. The complex optical distance $\Zp$ from the boundary to the singularity sets the spacing of the high overtones~\cite{Cardoso:2003cj,Musiri:2003rs,Natario:2004jd,Festuccia:2005pi,Festuccia:2008zx,Amado:2008hw}, and Hartnoll and Zhiboedov used it to read Kasner interiors~\cite{Hartnoll:2026vhu}. Measured from the singularity on the Lorentzian section, $\ell_\perp$ and $\tau$ are the transverse optical length and the proper time of a comoving observer inside the horizon.

A Dirac field of mass $m$ with $\Psi=(-g\,g^{rr})^{-1/4}e^{-i\omega t+ikx_\perp^1}\psi$ obeys a first-order radial equation~\cite{Liu:2009dm} in which the spin connection has been absorbed. With the flat gamma matrices $\Gamma^{\underline r}=\sigma_1$, $\Gamma^{\underline t}=i\sigma_2$ and $\Gamma^{\underline 1}=-\sigma_3$ acting on one two-component block $\phi=(\phi_1,\phi_2)^T$ of $\psi$, it reads
\begin{equation}
\frac{\dd\phi}{\dd x}=\big[-i\omega\,\sigma_3+W_m(x)\,\sigma_1+W_k(x)\,\sigma_2\big]\phi\,,\qquad W_k=k\sqrt{\frac{-g_{tt}}{g_\perp}}\,,\qquad W_m=m\sqrt{-g_{tt}}\,,
\label{eq:diracx}
\end{equation}
and the second block is obtained by $k\to-k$. At $k=m=0$ eq.~\eqref{eq:diracx} is solved by $\phi=(A\,e^{-i\omega x},B\,e^{i\omega x})^T$ everywhere, inside the horizon as well as outside: the massless Dirac field at zero momentum is not scattered by the geometry at all. This transparency follows from the conformal invariance of the massless field and from the planar symmetry. Arnold and Szepietowski noted it for Schwarzschild-AdS, where it is the reason why quasinormal modes require a non-zero mass or momentum~\cite{Arnold:2013gka}. All the scattering that produces quasinormal modes therefore comes from $k$ and $m$, which are weak couplings at high overtones, $|\omega|\gg k,m$. We call the cases with $m=0$ and with $k=0$ the momentum and the mass channel, respectively. The transparency is a property of the neutral, minimally coupled probe. A minimal charge coupling replaces $\omega$ by $\omega+q_\Psi A_t$ in eq.~\eqref{eq:diracx}, where it multiplies $\sigma_3$, and therefore preserves the transparency. A Pauli coupling enters in the off-diagonal position of the momentum term~\cite{Edalati:2010ww} and scatters the field even at $k=m=0$, through a further clock built from the radial electric field.

The boundary conditions select the modes. A massless field is fixed at the boundary by the ratio of its two components,
\begin{equation}
\phi(0)\propto\big(e^{i\chi},1\big)\,,\qquad\phi\propto r^m\,(1,1)\ \ (m>0)\,,\qquad\phi\propto e^{i\omega x}\,(0,1)\ \ (x\to\infty)\,,
\label{eq:bcs}
\end{equation}
where the second condition is the source-free falloff of a massive field in standard quantization and the third is the infalling condition at the horizon. The holographic conditions, the quantizations in which one $\Gamma^{\underline r}$-chirality vanishes at the boundary~\cite{Iqbal:2009fd}, are $\chi=0$ and $\pi$; they exchange source and response, and a general $\chi$ is the mixed condition $\phi_1-\phi_2=i\tan(\chi/2)(\phi_1+\phi_2)$. Most of our massless spectra use $\chi=-\pi/2$, the condition of Giammatteo and Jing~\cite{Giammatteo:2004wp} in the form $\psi_+=\psi_-$ that Arnold and Szepietowski use~\cite{Arnold:2013gka}, which gives the two chiralities equal weight and allows a direct comparison with their results. With $(\psi_+,\psi_-)^T=\phi_1(1,i)^T+\phi_2(1,-i)^T$ and their tortoise coordinate equal to $-x$ up to a constant, their radial equation becomes eq.~\eqref{eq:diracx}, and $\psi_+=\psi_-$ becomes $\phi_1/\phi_2=-i$, that is $\chi=-\pi/2$.

The couplings see the interior through the two lengths of eq.~\eqref{eq:clocks}: $W_k\,\dd x=k\,\dd\ell_\perp$ and $W_m\,\dd x=m\,\dd\tau$. Continued through the horizon, $\sqrt{g_{rr}}$ acquires a factor $-i$, so that on the Lorentzian section $W_k\,\dd x=-ik\,\dd\ell_\perp$ and $W_m\,\dd x=-im\,\dd\tau$, with the real interior lengths of the previous paragraph. Both are monotonic functions of the optical depth $x-x_s$, and we call them the clocks of the two channels: the momentum channel reads the transverse optical length and the mass channel the proper time. Near the singularity the geometry approaches a Kasner epoch, eq.~\eqref{eq:kasner} with constants $c_t$ and $c_x$. In Einstein gravity with scalar matter the exponents obey $p_t+(D-2)p_i=1$, and for Einstein-scalar interiors a second Kasner relation involves the exponent of the scalar; we use these relations only where stated. Then $x-x_s\propto\tau^{1-p_t}$ and $\ell_\perp\propto\tau^{1-p_i}$, and the clocks are powers of the optical depth,
\begin{equation}
\ell_\perp\simeq\hat\ell_0\,(x-x_s)^{a}\,,\qquad\tau\simeq\hat\tau_0\,(x-x_s)^{a_m}\,,\qquad a=\frac{1-p_i}{1-p_t}\,,\qquad a_m=\frac{1}{1-p_t}\,.
\label{eq:clockexp}
\end{equation}
The normalizations are $\hat\ell_0=[(1-p_t)c_t]^{a}/[(1-p_i)c_x]$ and $\hat\tau_0=[(1-p_t)c_t]^{a_m}$. The two clock exponents fix the two Kasner exponents, and with the Kasner relation they obey $a_m-a=1/(D-2)$.

\subsection{Reflection and quantization}
\label{sec:QC}

The ratio $\rho=\phi_1/\phi_2$ obeys the Riccati equation
\begin{equation}
\frac{\dd\rho}{\dd x}=-2i\omega\rho+(W_m-iW_k)-(W_m+iW_k)\,\rho^2\,,
\label{eq:riccati}
\end{equation}
with $\rho\to0$ at the horizon and, in the momentum channel, $\rho(0)=e^{i\chi}$ at the boundary. Solved to first order in $k$ from the horizon, it gives
\begin{equation}
\rho(0;\omega)=ik\,I(\omega)\,,\qquad I(\omega)=\int_0^\infty e^{2i\omega x}\,\frac{W_k}{k}\,\dd x=\int_{r_b}^{r_h}e^{2i\omega x(r)}\sqrt{\frac{g_{rr}}{g_\perp}}\;\dd r\,,
\label{eq:Born}
\end{equation}
an integral over the real exterior, from the boundary $r_b$ to the horizon $r_h$, that converges for $\im\omega>-\pi T$, since $W_k$ vanishes as $e^{-2\pi Tx}$ at the horizon, and is continued analytically below. At high overtones the integral is dominated by its end points. For $\omega$ on the ray $\arg\omega=-\arg\Zp$, along which the overtones lie, we rotate the path of integration at the boundary into the direction of steepest descent of $e^{2i\omega x}$. This produces the expansion of the boundary end point in powers of $1/\omega$, starting with $i/2\omega$, together with the part of the path that the rotation sweeps across. That part is a contour $\Gamma$ which comes in from a valley of $e^{2i\omega(x-x_s)}$, a direction in which it decays, encircles the singularity counterclockwise and leaves into the adjacent valley. It encloses every other singular point of the continued clock that the rotation sweeps. Such complex singular points, branch points of $x$ and of the clocks away from the Lorentzian section, play a central role from section~\ref{sec:transitions} on. Deformed onto steepest-descent paths, $\Gamma$ becomes a sum of Hankel contours wrapped around the singularity and around complex singular points of the clock. Since these are in general branch points rather than saddle points, we call the contour around a complex singular point a thimble in an extended sense, and say that $\Gamma$ catches the points whose thimbles appear (section~\ref{sec:branch}). Anti-Stokes lines are the curves on which the exponent of a WKB or thimble factor is purely imaginary, so that competing exponentials have equal modulus, and Stokes lines those on which it is real. The analytic continuation through the horizon adds the images of this contour under the monodromy of $x$, shifted by multiples of $i/2T$ with alternating signs of $W_k$, which sum to a factor $(1+e^{-\omega/T})^{-1}$.

Near the boundary $W_k\simeq k$, and the quadratic term of eq.~\eqref{eq:riccati} matters at first order in $k$ once the contribution of the singular region is of order one. Solving the Riccati equation in the boundary region with that contribution as initial value gives
\begin{equation}
\begin{gathered}
\rho(0)=\rho_s-\frac{k}{2\omega}\big(1-\rho_s^2\big)+O\Big(\frac{k^2}{\omega^2}\Big)\,,\\
\rho_s=\frac{k\,e^{2i\omega\Zp}I_s(\omega)}{1+e^{-\omega/T}}\,,\qquad I_s(\omega)=\int_\Gamma e^{2i\omega(x-x_s)}\,\dd\ell_\perp\,,
\end{gathered}
\label{eq:rhos}
\end{equation}
where $\ell_\perp$ is the clock of the Lorentzian section continued along $\Gamma$, and the factor $-i$ of its continuation has cancelled the factor $i$ of eq.~\eqref{eq:Born}. On the overtone ray the images are exponentially small and we drop them. Imposing $\rho(0)=e^{i\chi}$ gives $\rho_s=e^{i\chi}(1-ik\sin\chi/\omega)$, and the logarithm yields, with the scaled overtones $y_n=\omega_n\Zp/\pi$,
\begin{equation}
\boxed{\;y_n=n+\frac{\chi}{2\pi}-\frac{k\sin\chi}{2\pi\,\omega_n}+\frac{i}{2\pi}\ln\!\big[k\,I_s(\omega_n)\big]+O\big(k^2|\omega_n|^{-\min(2a,1)},\,k\,|\omega_n|^{-D}\big)\;}\,.
\label{eq:QC}
\end{equation}
The singular region thus enters through $I_s$, the Laplace--Stieltjes transform of the transverse clock with respect to the optical depth, taken along $\Gamma$ at the complex frequency $-2i\omega_n$.

The two remainders have different origins. The first, written for $a\neq\frac12$ with $a$ the exponent of the epoch resolved at $\omega_n$, is second-order scattering. For $a<\frac12$ it is local to the singular region and of relative order $k^2|\omega_n|^{-2a}$; for $a>\frac12$ the integral of $W_k^2$ converges at the singularity and the correction is analytic, $\propto k^2/\omega_n$; at $a=\frac12$ the two merge into $k^2\ln|\omega_n|/\omega_n$. The second comes from the higher end-point terms of the boundary, where $W_k/k-1$ vanishes as $x^{D-1}$ in the backgrounds studied here; with the full clock in $I_s$ no other term arises. Equation~\eqref{eq:QC} is therefore an expansion of the reflection in $k$ at fixed frequency, not in $1/n$: for $a<\frac12$ the second-order remainder decays more slowly with $n$ than the boundary term, and section~\ref{sec:crossover} resums it. Its derivation drops the images, which requires $\re\omega_n\gg T$, and so applies only while the logarithmic term, which grows as $k\to0$ at fixed $n$, leaves $\omega_n$ in that region. The derivation presupposes an anti-Stokes line from the boundary to the singular region, the topology assumed by Hartnoll and Zhiboedov~\cite{Hartnoll:2026vhu}. It also requires a contour $\Gamma$ that includes every swept singular point and an $I_s$ that does not vanish near $\omega_n$.

The boundary condition enters only through the offset $\chi/2\pi$ and the boundary term. For the holographic conditions the boundary term vanishes at this order, and for $\chi=-\pi/2$ the offset is $-\frac14$, equivalent to $\frac34$ after relabelling $n$. The map $k\to-k$, $\rho\to-\rho$ leaves eq.~\eqref{eq:riccati} at $m=0$ invariant and shifts $\chi$ by $\pi$, so that the second block has the spectrum of the first at $\chi+\pi$, shifted at large $n$ by half a spacing. Appendix~\ref{app:local} confirms numerically that the holographic conditions differ from $\chi=-\pi/2$ only through these terms.

In the mass channel $W_m\simeq m/x$ near the boundary, and the first-order integral diverges there; the boundary region is a Bessel problem instead. Its source-free solution has $\phi_1+\phi_2\propto\sqrt x\,J_{m-1/2}(\omega x)$ and $\phi_1-\phi_2\propto-i\sqrt x\,J_{m+1/2}(\omega x)$ with a common constant, and for $\omega x\gg1$ it reaches $\rho\,e^{2i\omega x}\to e^{i\pi m}$. The interior gives $\rho_s=im\,e^{2i\omega\Zp}I^\tau_s(\omega)$ with $I^\tau_s=\int_\Gamma e^{2i\omega(x-x_s)}\,\dd\tau$; the first-order solution of the mass channel carries no factor $i$, so that the factor from the continuation of $\dd\tau$ survives. Matching the two regions yields
\begin{equation}
\boxed{\;y_n=n+\frac34+\frac m2+\frac{i}{2\pi}\ln\!\big[m\,I^\tau_s(\omega_n)\big]+\dots\;}\,,
\label{eq:QCm}
\end{equation}
after the same relabelling. Unless stated otherwise the momentum channel uses $k=\pi T/4$ and $\chi=-\pi/2$, and the mass channel $m=\frac14$. When both couplings are present the mass term is suppressed relative to the momentum term by $(m/k)\,|\omega_n|^{a-a_m}$, which is $(m/k)\,|\omega_n|^{-1/(D-2)}$ under the Kasner relation and decays slowly; our spectra treat the two channels separately.

\subsection{Reading the two Kasner exponents}
\label{sec:single}

What does the spectrum record when the interior ends in a single Kasner epoch? In this case the clocks are pure powers of the optical depth throughout the singular region, eq.~\eqref{eq:clockexp}, and the transforms of eqs.~\eqref{eq:QC} and \eqref{eq:QCm} are elementary. With $\Gamma$ running counterclockwise around $x_s$, from the valley reached clockwise from the Lorentzian section to the one reached counterclockwise,
\begin{equation}
\int_\Gamma e^{2i\omega(x-x_s)}\,\dd\big[(x-x_s)^a\big]=\Gamma(1+a)\big(1-e^{-2\pi ia}\big)(-2i\omega)^{-a}\,,
\label{eq:hankel}
\end{equation}
Hankel's representation of the gamma function, with the principal value of $(-2i\omega)^{-a}$. Inserting it gives
\begin{equation}
\boxed{\;y_n=n+\frac34+\frac m2+\frac{i}{2\pi}\ln\!\Big[g\,\hat c_0\,\Gamma(1+a)\big(1-e^{-2\pi ia}\big)(-2i\omega_n)^{-a}\Big]+\dots\;}\,,
\label{eq:singleKasner}
\end{equation}
with $(g,\hat c_0,a)=(k,\hat\ell_0,a)$ in the momentum channel and $(m,\hat\tau_0,a_m)$ in the mass channel; for a general boundary condition the constant $\frac34$ of the momentum channel becomes $\chi/2\pi$.

The logarithm of $\omega_n\simeq\pi n/\Zp$ makes the imaginary part decrease logarithmically with the overtone number,
\begin{equation}
2\pi\im y_n=-a\ln n+2\pi\,\mathcal C+o(1)\,,\qquad\mathcal C=\frac{1}{2\pi}\ln\!\big[2|\sin\pi a|\,\Gamma(1+a)\,g\,\hat c_0\big]-\frac{a}{2\pi}\ln\frac{2\pi}{|\Zp|}\,,
\label{eq:singleIm}
\end{equation}
while $\re y_n-n$ tends to a constant fixed by the phases of eq.~\eqref{eq:singleKasner}. The coefficient of $-\ln n$ is the clock exponent itself. This is the main advantage of the Dirac probe. Its spectrum is linear in the coupling inside the logarithm, so that the exponent appears in the overtones directly. For a scalar the coupling enters at second order, and the exponent must be extracted from the derivative of $\omega_n$ with respect to $k^2$ or $m^2$, where it appears doubled~\cite{Hartnoll:2026vhu,Xiao:2026pir}. For Schwarzschild-AdS$_D$, with $a=(D-3)/2(D-2)$, eq.~\eqref{eq:singleKasner} reproduces the spin-$\frac12$ asymptotics that Arnold and Szepietowski obtained at first order in the momentum~\cite{Arnold:2013gka}. This includes the constant $\re y_n-n\to\frac12+(D-3)^2/8(D-1)(D-2)$ at $\chi=-\pi/2$; for the holographic conditions the constants in four dimensions are $\frac{37}{48}$ and $\frac{13}{48}$. Their formula assumes $k\neq0$ and diverges as $k\to0$; at $k=0$ the mass itself scatters, through the proper-time clock and with the exponent $a_m$, which equals $1-a$ in Schwarzschild-AdS, as in the improved spin-$\frac12$ formula of Arnold, Szepietowski and Vaman~\cite{Arnold:2013zva}. The logarithms of eq.~\eqref{eq:singleKasner} parallel the $\ln n$ correction found perturbatively for electromagnetic perturbations of Schwarzschild-AdS$_4$~\cite{Musiri:2005ev}.

The two channels together give both Kasner exponents,
\begin{equation}
p_t=1-\frac{1}{a_m}\,,\qquad p_i=1-\frac{a}{a_m}\,,
\label{eq:kasnerinverse}
\end{equation}
without assuming a Kasner relation. The reconstruction requires that the singularity generate the leading reflection: neither $a$ nor $a_m$ may be a positive integer, for which the factor $1-e^{-2\pi ia}$ of eq.~\eqref{eq:hankel} vanishes, and no complex singular point may contribute a term that is not subleading to that of the singularity; section~\ref{sec:twocharge} gives an example in which the second condition fails. With the relation $p_t+(D-2)p_i=1$ either channel suffices, and the pair tests it through $a_m-a=1/(D-2)$. For scalars the second channel was noted by Hartnoll and Zhiboedov~\cite{Hartnoll:2026vhu}, and Xiao, Nian and Li extracted both exponents from the dependence on momentum and mass~\cite{Xiao:2026pir}.

\begin{table}[t]
\centering\footnotesize\setlength{\tabcolsep}{2.3pt}
\begin{tabular}{@{}llllllll@{}}
\toprule
& & \multicolumn{4}{c}{exponent of $\ln n$} & \multicolumn{2}{c}{constant $\mathcal C$}\\
\cmidrule(lr){3-6}\cmidrule(l){7-8}
background & channel & predicted & $n^{-2a},n^{-1}$ & clock powers & complex fit & predicted & fitted\\
\midrule
SAdS$_4$ & $k=\pi T$ & $a=\frac14$ & $0.246$--$0.248$ & $0.2501\pm0.0002$ & $0.249999$ & $0.06606$ & $0.06607\pm0.00002$\\
 & $m=\frac14$ & $a_m=\frac34$ & $0.7501$--$0.7505$ & $0.7500\pm0.0003$ & $0.750001$ & $-0.35741$ & $-0.35741\pm0.00002$\\
EinSV1 & $k=\pi T$ & $a=\frac38$ & $0.372$--$0.374$ & $0.3750\pm0.0003$ & $0.375001$ & $0.02622$ & $0.02622\pm0.00001$\\
 & $m=\frac14$ & $a_m=\frac78$ & $0.877$--$0.878$ & $0.8747\pm0.0008$ & $0.875005$ & $-0.50721$ & $-0.50723\pm0.00004$\\
EinSV2 & $k=\pi T$ & $a=\frac34$ & $0.760$--$0.763$ & $0.7502\pm0.0010$ & $0.75025$ & $-0.09414$ & $-0.09414\pm0.00010$\\
 & $m=\frac14$ & $a_m=\frac54$ & $1.207$--$1.217$ & $1.260\pm0.019$ & $1.253$ & $-0.33705$ & $-0.33687\pm0.00061$\\
\midrule
\multicolumn{8}{@{}l}{\emph{Kasner exponents $(p_t,p_i)$ from the two exponents fitted with clock powers, eq.~\eqref{eq:kasnerinverse}}}\\
SAdS$_4$ & \multicolumn{2}{l}{exact $(-\frac13,\frac23)$} & \multicolumn{5}{l}{$(-0.3333\pm0.0005,\ 0.6666\pm0.0002)$}\\
EinSV1 & \multicolumn{2}{l}{exact $(-\frac17,\frac47)$} & \multicolumn{5}{l}{$(-0.143\pm0.001,\ 0.571\pm0.001)$}\\
EinSV2 & \multicolumn{2}{l}{exact $(\frac15,\frac25)$} & \multicolumn{5}{l}{$(0.206\pm0.012,\ 0.404\pm0.009)$}\\
\bottomrule
\end{tabular}
\caption{Single Kasner epoch (SAdS$_4$: Schwarzschild-AdS$_4$): the coefficient of $-\ln n$ in $2\pi\im y_n$ and the constant $\mathcal C$ of eq.~\eqref{eq:singleIm}, fitted to the $43$ computed modes of each spectrum, all $n$ from $3$ to $40$ and every fourth up to $60$, in windows that start at $n_{\min}=6$--$18$. The column ``$n^{-2a},n^{-1}$'' gives the range of fits whose corrections are only these two powers. ``Clock powers'' uses the correction powers that the known background predicts through its clock and the remainder of eq.~\eqref{eq:QC} (appendix~\ref{app:fits-single}); its uncertainty is the larger of half the spread over the windows and the shift caused by relabelling the modes $n\to n\pm1$. ``Complex fit'' fits the complex condition $y_n-n=\gamma-(ia/2\pi)\ln y_n+\sum_pc_py_n^{-p}$ with the same powers, which contains the implicit logarithms of eq.~\eqref{eq:singleKasner}. The constants are fitted with the exponent fixed to its predicted value.}
\label{tab:single}
\end{table}

The finite-$n$ corrections to eq.~\eqref{eq:singleIm} are set by the remainder of eq.~\eqref{eq:QC} and by the next term of the clock. For matter with $T^t{}_t=T^x{}_x$, such as neutral scalars, the $tt$ and $xx$ Einstein equations combine into the radial conservation law associated with the scaling symmetry of planar black branes~\cite{Hartnoll:2020fhc},
\begin{equation}
\partial_r\Big(\frac{-g_{tt}}{g_\perp}\Big)=-4\pi T\,g_\perp(r_h)^{\frac{D-2}{2}}\,\frac{\sqrt{-g_{tt}\,g_{rr}}}{g_\perp^{D/2}}\,,
\label{eq:ratio}
\end{equation}
with $r$ increasing from the boundary. In the gauge $g_\perp=1/r^2$ the right-hand side contains $g_{tt}$ and $g_{rr}$ only through their product, which does not involve the blackening function, and integrating from the horizon gives $-g_{tt}/g_\perp$ as its Kasner power plus a constant that depends on the whole interior. Since $\dd\ell_\perp/\dd x=\sqrt{-g_{tt}/g_\perp}$, the transverse clock depends on the metric only through the ratio $g_{tt}/g_\perp$, and $x(r)$ only through this ratio and $\sqrt{-g_{tt}g_{rr}}/g_\perp$, which is fixed by the matter. The constant therefore corrects the clock by a relative factor $(x-x_s)^{2(1-a)}$, and the transform turns this into a correction to the scaled overtones, the horizon term,
\begin{equation}
\delta y_n\propto n^{-2(1-a)}\,,\qquad2(1-a)=\frac{2(p_i-p_t)}{1-p_t}\,,
\label{eq:horizonpower}
\end{equation}
unless the matter contributes a correction that decays more slowly, as it does for the background EinSV1 below (appendix~\ref{app:fits-single}). With this proviso the horizon sets the finite-$n$ corrections of the transform; the second-order remainder of eq.~\eqref{eq:QC} is separate. They decay quickly when the epoch is far from isotropy and slowly when $p_t$ is close to $p_i$: the power is $\frac32$ for Schwarzschild-AdS$_4$ but only $\frac12$ for the background EinSV2 below.

Exact quasinormal modes of three backgrounds, computed numerically in the full geometry (appendix~\ref{app:qnm}), test these statements: Schwarzschild-AdS$_4$ and the two exact Einstein-scalar solutions EinSV1 and EinSV2 of Hartnoll and Zhiboedov~\cite{Hartnoll:2026vhu}, built with the scalar potential of Aceña et al.~\cite{Acena:2013jya}. In the conformal frame $\dd s^2=\Omega\,(-f\,\dd t^2+\dd r^2/f+\dd\vec x_\perp^{\,2})$ both have $\Omega=9r^2/(r^3-1)^2$, with $37r\,f=10+19r+10r^3-2r^6$ for EinSV1 and $71r\,f=32r^6-160r^3+359r-160$ for EinSV2, boundary at $r=1$ and Kasner exponents $(p_t,p_i)=(-\frac17,\frac47)$ and $(\frac15,\frac25)$. EinSV2 has $p_t>0$, so that $a>\frac12$ and $a_m>1$, and its horizon term decays only as $n^{-1/2}$; its Kasner exponents are the Kasner inversion of those of EinSV1~\cite{Hartnoll:2020fhc}.

The spectra confirm the single-epoch condition in both channels, with $k=\pi T$ in the momentum channel. Fits with the finite-overtone correction powers predicted from the known background recover all six clock exponents to within $1\%$, and the constants within the spread of the fits (table~\ref{tab:single}). The slow horizon term is essential in EinSV2: a fit without it, with only the powers $n^{-2a}$ and $n^{-1}$, biases the reconstructed $p_t$ by more than $10\%$. Appendix~\ref{app:fits-single} compares the fitting procedures.

\section{One-charge transitions and the overshoot}
\label{sec:transitions}

What governs the spectrum when the interior passes from one Kasner epoch to another? We answer this in three exactly known backgrounds with a single transition, in a limit in which the transition is resolved by the overtones and the transforms of section~\ref{sec:QC} reduce to universal functions of one variable. The effective exponent of the spectrum turns out to be non-monotonic across the transition, although the local Kasner exponent of the clocks on the real interior is monotonic, and the explanation has two layers. The transform of the singularity alone already overshoots, because the overtones sample the clock along a complex direction, and a complex singular point caught by the contour adds most of the overshoot in the five-dimensional models. The same caught point, amplified by the estimator of Hartnoll and Zhiboedov, accounts for most of the overshoot of the scalar cardiogram.

\subsection{Scaling geometry and the physical contour}
\label{sec:scaling}

The first background is the five-dimensional Einstein--Maxwell--dilaton (EMD) brane that Hartnoll and Zhiboedov used to study a Kasner transition with scalar probes~\cite{Hartnoll:2026vhu}, a member of the family of analytic hairy black holes of Areán, Jeong, Pedraza and Qu~\cite{Arean:2024pzo},
\begin{equation}
\begin{gathered}
\dd s^2=\frac{H^{4/15}}{r^2}\Big[-\frac{f}{H^{4/5}}\,\dd t^2+\frac{\dd r^2}{f}+\dd\vec x_\perp^{\,2}\Big]\,,\\
H=1+Qr^2\,,\qquad f=H^{4/5}-(1+Q)^{4/5}r^4\,,
\end{gathered}
\label{eq:emd}
\end{equation}
with the boundary at $r=0$, the horizon at $r=1$ and the singularity at $r\to\infty$. The second is the one-charge STU brane of five-dimensional $\mathcal N=2$ gauged supergravity~\cite{Behrndt:1998jd,Cvetic:1999xp},
\begin{equation}
\dd s^2=-H^{-2/3}f\,\dd t^2+H^{1/3}\Big(\frac{\dd r^2}{f}+r^2\,\dd\vec x_\perp^{\,2}\Big)\,,\qquad H=1+\frac{q}{r^2}\,,\qquad f=r^2+q-\frac{1+q}{r^2}\,,
\label{eq:stu}
\end{equation}
and the third its four-dimensional analogue~\cite{Duff:1999gh},
\begin{equation}
\dd s^2=-H^{-1/2}f\,\dd t^2+H^{1/2}\Big(\frac{\dd r^2}{f}+r^2\,\dd\vec x_\perp^{\,2}\Big)\,,\qquad H=1+\frac qr\,,\qquad f=r^2H-\frac{1+q}{r}\,,
\label{eq:q4}
\end{equation}
both with the horizon at $r=1$ and the singularity at $r=0$. At small charge each interior passes from an intermediate epoch, the Kasner epoch of Schwarzschild-AdS, to a final epoch, deep inside the horizon where $H$ departs from one (table~\ref{tab:scaling}). The temperatures of the three backgrounds are $T=(5+3Q)/[5\pi(1+Q)^{3/5}]$, $(2+q)/(2\pi\sqrt{1+q})$ and $(3+2q)/(4\pi\sqrt{1+q})$.

\begin{table}[t]
\centering\footnotesize
\begin{tabular}{@{}llll@{}}
\toprule
 & EMD & STU & 4D\\
\midrule
scaling variable $\sigma$ & $1/(\sqrt Q\,r)$ & $r/\sqrt q$ & $r/q$\\
$X'(\sigma)$ & $\sigma^{6/5}(1+\sigma^2)^{2/5}$ & $\sigma(1+\sigma^2)^{1/2}$ & $\sigma^{1/2}(1+\sigma)^{1/2}$\\
$c(\sigma)$ & $\sigma$ & $\sigma$ & $\sigma^{1/2}$\\
$\mathcal T'(\sigma)$ & $\sigma^{11/15}(1+\sigma^2)^{2/15}$ & $\sigma^{2/3}(1+\sigma^2)^{1/6}$ & $\sigma^{1/4}(1+\sigma)^{1/4}$\\
$\kappa$ & $Q^{3/2}(1+Q)^{-4/5}$ & $q^{3/2}/(1+q)$ & $q^2/(1+q)$\\
$\kappa_\ell$ & $Q^{1/2}(1+Q)^{-2/5}$ & $\sqrt{q/(1+q)}$ & $2\sqrt{q/(1+q)}$\\
$\kappa_\tau$ & $Q(1+Q)^{-2/5}$ & $q/\sqrt{1+q}$ & $q^{3/2}/\sqrt{1+q}$\\
$(p_t,p_i)$ & $(-\frac12,\frac12)\to(-\frac{7}{26},\frac{11}{26})$ & $(-\frac12,\frac12)\to(-\frac15,\frac25)$ & $(-\frac13,\frac23)\to(-\frac15,\frac35)$\\
$a$ & $\frac13\to\frac{5}{11}$ & $\frac13\to\frac12$ & $\frac14\to\frac13$\\
$a_m$ & $\frac23\to\frac{26}{33}$ & $\frac23\to\frac56$ & $\frac34\to\frac56$\\
zeros of $H$ & $\sigma=\pm i$ & $\sigma=\pm i$ & $\sigma=-1$\\
$X$ at the zeros & $\frac12\mathrm B(\frac{11}{10},\frac75)\,e^{\pm11\pi i/10}$ & $-\frac13$ & $\pm i\pi/8$\\
$\arg\ts$ on the overtone ray & $-3\pi/4$ & $-3\pi/4$ & $-5\pi/6$\\
\bottomrule
\end{tabular}
\caption{Double-scaling data of the three one-charge backgrounds of section~\ref{sec:scaling} (4D: the four-dimensional brane): the scaling variable, the optical depth $X$ in units of $\kappa$ and the two clocks of eq.~\eqref{eq:dslimit}, their normalizations, the intermediate and final Kasner epochs with the exponents of the two channels, the complex singular points and the direction of the scaled frequency $\ts=-2i\kappa\omega$ at high overtones. The values of $X$ at the zeros of $H$ are continued from the Lorentzian section $\sigma>0$ through $\re\sigma>0$; $\mathrm B$ is Euler's beta function.}
\label{tab:scaling}
\end{table}

The transition region shrinks towards the singularity as the charge decreases, and the overtones that resolve it grow. The double-scaling limit, in which $Q\to0$ at fixed $s=2\kappa|\omega_n|$~\cite{Hartnoll:2026vhu}, keeps both in view. In terms of the scaling variable $\sigma$ of table~\ref{tab:scaling}, the optical depth and the two clocks on the Lorentzian section take the form
\begin{equation}
x-x_s=\kappa\,X(\sigma)\,,\qquad\ell_\perp=\kappa_\ell\,c(\sigma)\,,\qquad\tau=\kappa_\tau\,\mathcal T(\sigma)\,,\qquad\ts=-2i\kappa\,\omega\,,
\label{eq:dslimit}
\end{equation}
with $X$, $c$ and $\mathcal T$ independent of the charge and vanishing at $\sigma=0$, the singularity; their derivatives and the normalizations $\kappa$, $\kappa_\ell$, $\kappa_\tau$ are listed in table~\ref{tab:scaling}. The transforms of eqs.~\eqref{eq:QC} and \eqref{eq:QCm} become, up to the factors $\kappa_\ell$ and $\kappa_\tau$, the crossover functions
\begin{equation}
J_k(\ts)=\int_\Gamma e^{-\ts X(\sigma)}\,\dd c(\sigma)\,,\qquad J_m(\ts)=\int_\Gamma e^{-\ts X(\sigma)}\,\dd\mathcal T(\sigma)\,,
\label{eq:Jdef}
\end{equation}
and the first-order conditions read
\begin{equation}
y_n=n+\frac34+\frac m2+\frac{k}{2\pi\omega_n}\Big|_{m=0}+\frac{i}{2\pi}\ln\!\big[\varepsilon\,J(\ts_n)\big]\,,\qquad\varepsilon=k\kappa_\ell\ \ \text{or}\ \ m\kappa_\tau\,,
\label{eq:QCds}
\end{equation}
where the boundary term is present in the momentum channel only and $J$ is $J_k$ or $J_m$. At small $s$ the overtones resolve only the region $|\sigma|\gg1$, where the intermediate epoch holds and $J$ reduces to the transform~\eqref{eq:hankel} of its clock; at large $s$ they resolve the final epoch near $\sigma=0$. The crossover functions interpolate between the two power laws, and the optical depth $\kappa$ and the clock normalization $\varepsilon$ are the only data of the transition that enter at first order.

The functions $X'$ and $\mathcal T'$, and with them the measure $\dd c/\dd X=c'/X'$ of the momentum channel, are not analytic at the zeros of $H$, at which the scalars of the background diverge. In the five-dimensional models these lie at $\sigma=\pm i$, off the Lorentzian section, and approach the singularity in the complex $x$-plane at the same rate as the transition, with $X(\pm i)$ finite (table~\ref{tab:scaling}). Together with $\sigma=0$ they form a cluster of branch points of the continued clocks, the complex singular points of the transition. In four dimensions the zero of $H$ lies at $\sigma=-1$, on the real axis beyond the singularity. Whether such points contribute to the spectrum depends on the contour $\Gamma$.

Two independent tests show that the physical contour encloses the whole cluster of branch points and not only the singularity. The alternative is the \emph{keyhole}, the Hankel contour around $\sigma=0$ alone, whose legs follow the steepest-descent paths from the singularity on the sheets continued around $\sigma=0$. Its transform, taken with the orientation of $\Gamma$, is the keyhole term $-J_{\rm key}$, the contribution of the singularity alone.

\begin{figure}[t]
\centering
\includegraphics[width=\linewidth]{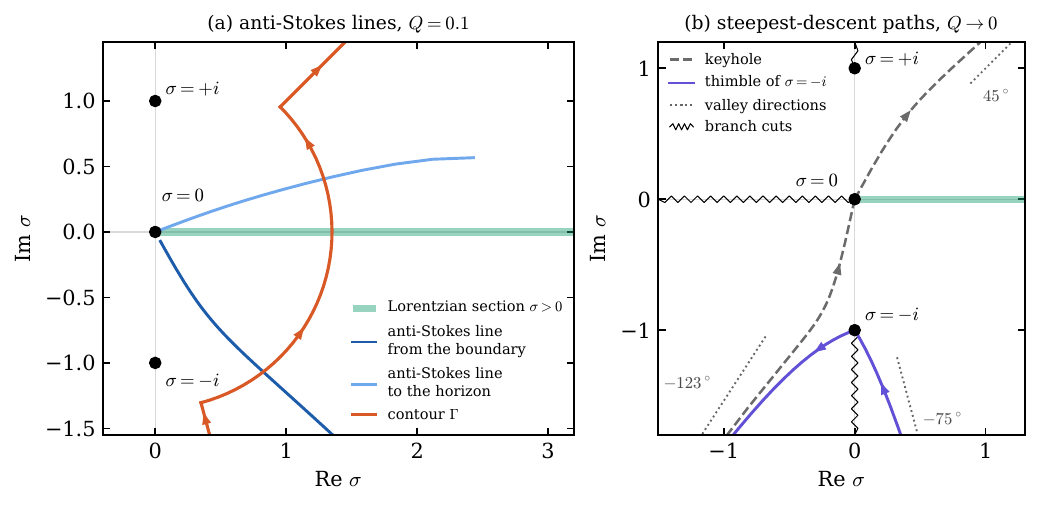}
\caption{The complex $\sigma$-plane of the EMD brane. (a) Anti-Stokes lines of the exact geometry at $Q=0.1$ on the overtone ray: the line from the boundary and the line to the horizon both end at the singularity $\sigma=0$ and bracket the Lorentzian section $\sigma>0$ (green), while the zeros of $H$ at $\sigma=\pm i$ lie outside the sector between them; the physical contour $\Gamma$ joins their valleys. (b) Steepest-descent paths in the double-scaling limit for $\arg\ts=-3\pi/4$: the two legs of the keyhole from $\sigma=0$ and the thimble of $\sigma=-i$; the lower leg of the keyhole passes $\sigma=-i$ and ends at $-123^\circ$ on another sheet instead of the valley at $-75^\circ$.}
\label{fig:stokes}
\end{figure}

The first test needs no quasinormal modes. The exact first-order integral~\eqref{eq:Born}, defined on the real exterior and continued analytically in $\omega$ at the horizon, has the asymptotic form
\begin{equation}
I(\omega)\simeq\frac{i}{2\omega}-i\kappa_\ell\,e^{2i\omega\Zp}J_k(\ts)
\label{eq:bornasym}
\end{equation}
at frequencies $\omega=\pi y/\Zp$ with real $y$ on the overtone ray. On the physical contour $\Gamma$ this formula reproduces the exact integral: for EMD at $Q=0.01$ and $y=30.5$ the relative error is $0.03\%$, whereas with $J_k$ replaced by the keyhole term $-J_{\rm key}$ it is $36\%$. Appendix~\ref{app:contour} extends this comparison to $Q=0.1$ and to the STU and two-charge branes (table~\ref{tab:born}).

The second test is the global anti-Stokes geometry, which fixes the valleys between which $\Gamma$ runs. In the exact EMD geometry at $Q=0.1$, the anti-Stokes line from the boundary enters the scaling region and reaches the singularity in the direction that the final epoch predicts. The line to the horizon leaves the singularity in its predicted direction as well (figure~\ref{fig:stokes}(a) and appendix~\ref{app:contour}). The two lines bracket the Lorentzian section, as Hartnoll and Zhiboedov assumed, and leave the points $\sigma=\pm i$ outside the sector between them. The contour that joins their valleys at large $|\sigma|$ therefore passes on the far side of the whole cluster, and cannot be shrunk onto the keyhole without crossing the branch cuts of $\pm i$. Figure~\ref{fig:stokes}(b) shows the resolution: the lower leg of the keyhole passes $\sigma=-i$ and ends on another sheet, and the steepest-descent path through $\sigma=-i$ makes up the difference, as section~\ref{sec:branch} makes precise.

\subsection{The crossover in the two Dirac channels}
\label{sec:crossover}

In the double-scaling limit eq.~\eqref{eq:QCds} makes the spectrum a function of $s$ alone: once $\ln\varepsilon$ and the boundary term are subtracted, $2\pi\im y_n$ equals $\ln|J(\ts_n)|$ and $\re y_n-n$ equals $\frac34+\frac m2-\arg J/2\pi$. Exact spectra at different charges must therefore collapse onto one curve per model and channel. Figure~\ref{fig:collapse} shows this for the momentum channel of all three backgrounds, with the spectra of appendix~\ref{app:qnm} covering more than three decades in $s$. Evaluated at the complex $\ts_n$ of each mode, the crossover functions reproduce both the modulus and the phase of the quantization condition (appendix~\ref{app:local}). The keyhole term instead is off by a constant factor at small $s$, as the test of the contour in section~\ref{sec:scaling} found.

\begin{figure}[t]
\centering
\includegraphics[width=\linewidth]{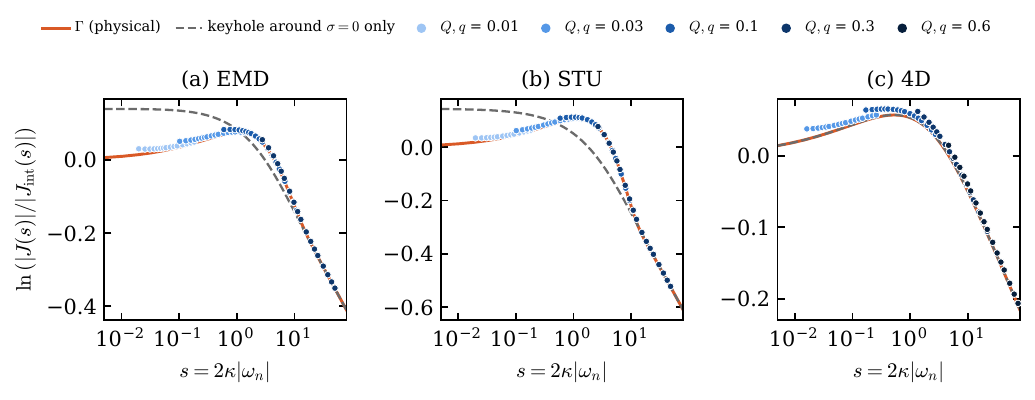}
\caption{Collapse of the momentum-channel spectra onto the crossover functions. The vertical axis is $\ln|J(s)|$ relative to the transform $J_{\rm int}$ of the intermediate epoch, whose modulus is $2\sin\frac\pi3\,\Gamma(\frac43)\,3^{1/3}s^{-1/3}$ in five dimensions and $2\sin\frac\pi4\,\Gamma(\frac54)\,2^{1/4}s^{-1/4}$ in four, extracted from the exact modes through eq.~\eqref{eq:QCds} with the boundary term removed, against $s=2\kappa|\omega_n|$. Points: exact modes at the charges indicated; solid: $J_k$ on the physical contour $\Gamma$; dashed: the keyhole term around $\sigma=0$ only (in four dimensions the two coincide).}
\label{fig:collapse}
\end{figure}

The first-order condition leaves residuals that decay slowly, because the second-order remainder of eq.~\eqref{eq:QC} falls only as $|\omega_n|^{-2a}$ with $a=\frac13$ in the intermediate epoch. In the double-scaling limit this remainder is local, and the scattering by the singular region can be solved to all orders in $\varepsilon$. With $\phi=(A\,e^{-i\omega(x-x_s)},B\,e^{i\omega(x-x_s)})$ and eq.~\eqref{eq:dslimit}, the momentum channel of eq.~\eqref{eq:diracx} becomes
\begin{equation}
\frac{\dd A}{\dd\sigma}=-\varepsilon\,c'(\sigma)\,e^{-\ts X(\sigma)}\,B\,,\qquad\frac{\dd B}{\dd\sigma}=\varepsilon\,c'(\sigma)\,e^{\ts X(\sigma)}\,A\,,
\label{eq:local}
\end{equation}
which depends on the charge only through $\ts$ and $\varepsilon$. We define $R_{\rm loc}(\ts,\varepsilon)$ as the ratio $A/B$, continued along $\Gamma$, of the solution that is recessive in the valley on the horizon side. Numerically it is a ratio of Wronskians of solutions that are recessive in the two valleys and in the hill between them, a direction in which the exponential grows (appendix~\ref{app:local}). To first order $R_{\rm loc}=\varepsilon J_k$, and the improved condition is
\begin{equation}
\boxed{\;y_n=n+\frac34+\frac{k}{2\pi\omega_n}+\frac{i}{2\pi}\ln R_{\rm loc}(\ts_n,\varepsilon)\;}\,,
\label{eq:improved}
\end{equation}
exact in $\varepsilon$ within the double-scaling limit and of first order in $k/\omega_n$ at the boundary. It reduces the residuals of the first-order condition by an order of magnitude or more. What remains is the horizon term of section~\ref{sec:single}, a correction $c_\vartheta\,\omega^{-\vartheta}$ to $y_n$ with $\vartheta=2(1-a)$ and $c_\vartheta$ given in eq.~\eqref{eq:ctheta}, and at larger $s$ a floor set by the corrections of order $Q^2$ to the double-scaling limit, $q^3$ in four dimensions (appendix~\ref{app:local} and figure~\ref{fig:residuals}).

\begin{figure}[t]
\centering
\includegraphics[width=\linewidth]{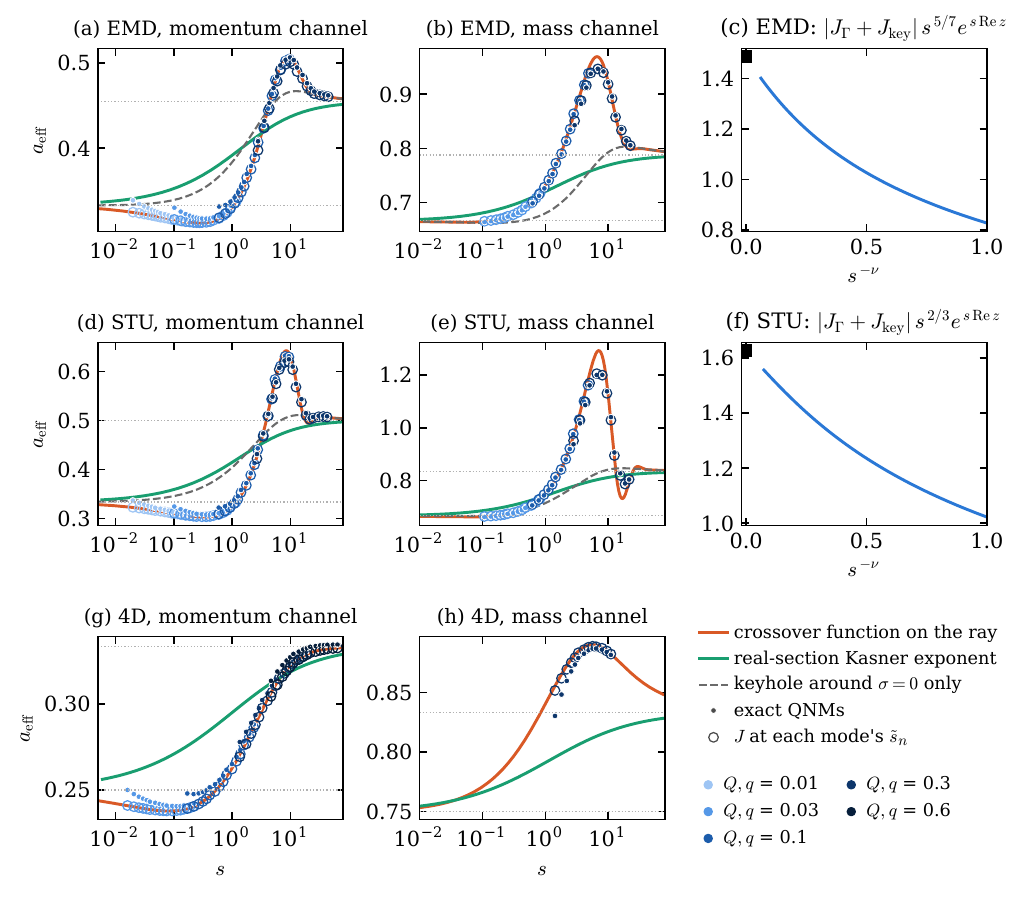}
\caption{Effective exponent $a_{\rm eff}$ across the transition in the momentum ($k=\pi T/4$) and mass ($m=\frac14$, $k=0$) channels of the three models; the mass-channel points are for $Q,q=0.03$, $0.1$ and $0.3$ ($q=0.3$ in four dimensions). Orange: crossover function on the physical contour along the overtone ray; dashed: the keyhole term around $\sigma=0$ only; green: the local Kasner exponent $\dd\ln c/\dd\ln X$ ($\dd\ln\mathcal T/\dd\ln X$ in the mass channel) of the clock on the Lorentzian section (``real-section Kasner exponent''), at $X=1/s$; dotted horizontal lines: the exponents of the two epochs. Filled points: exact modes at the charges indicated; open circles: the crossover function at the complex $\ts_n$ of each mode. Panels (c) and (f) show $|J_\Gamma+J_{\rm key}|\,s^{\nu}e^{s\re z}$ against $s^{-\nu}$, which tends to the predicted thimble amplitude $|C|$ (square) of eq.~\eqref{eq:thimbleamp}.}
\label{fig:cardiogram}
\end{figure}

Beyond first order the mass problem, unlike the momentum channel, is not local. Its second-order term contains $\int\mathcal T'^2/X'\,\dd\sigma$, whose integrand tends to a constant at large $\sigma$ because $\mathcal T'^2/X'\to1$ there ($\mathcal T'\simeq\sigma$ and $X'\simeq\sigma^2$ in five dimensions, $\mathcal T'\simeq\sigma^{1/2}$ and $X'\simeq\sigma$ in four), so that the integral diverges in the intermediate epoch and the scattering at second order involves the whole exterior. A local resummation analogous to eq.~\eqref{eq:improved} therefore does not exist, and a naive one makes the agreement worse. The first-order mass condition, eq.~\eqref{eq:QCds} with $J_m$, nevertheless reproduces the spectra and the phase constant $\frac34+\frac m2$ in all three models (appendix~\ref{app:local}). Since $a_m>\frac12$, the leading correction is an analytic term $\propto m^2/\omega_n$, and in Schwarzschild-AdS$_4$ halving the mass divides the residual by four (appendix~\ref{app:fits-single}).

The local slope of the crossover function,
\begin{equation}
a_{\rm eff}(s)=-\frac{\dd\ln|J(\ts)|}{\dd\ln s}\,,
\label{eq:aeff}
\end{equation}
is the exponent that the spectrum displays at the scale $s$; for a computed spectrum it is minus the centred difference of $2\pi\im y_n$ with respect to $\ln s_n$, where $s_n=|\ts_n|$, with the boundary term removed. In a single epoch it is the constant $a$ of section~\ref{sec:single}, and across a transition it tends to the exponents of the intermediate and final epochs at small and large $s$. Figure~\ref{fig:cardiogram} shows that it is not monotonic in between. In all three models and both channels it dips below the intermediate value or overshoots the final one or both, and the exact modes follow the crossover functions evaluated at their own complex $\ts_n$ (table~\ref{tab:budget} lists the extrema).

The local Kasner exponent of the clock on the Lorentzian section, $\dd\ln c/\dd\ln X$, or $\dd\ln\mathcal T/\dd\ln X$ in the mass channel, increases monotonically from the intermediate to the final value over the whole range of figure~\ref{fig:cardiogram}, where it is drawn at $X=1/s$, in all six cases. An overtone--depth map relates the scale $s$ of the overtones to a depth $X$ in the interior. The map of Hartnoll and Zhiboedov is a scaling relation between overtone number and optical depth, without a fixed numerical prefactor~\cite{Hartnoll:2026vhu}; with unit prefactor it reads $X=2/s$ in our variables. Any monotonic map of this kind turns the monotonic local Kasner exponent into a monotonic function of $s$, and therefore cannot identify the effective exponent of the spectrum with the local Kasner exponent across a transition. The Laplace transform of the same clocks along the real interior, at real $\ts$, is monotonic as well, so that the non-monotonicity is a property of the complex direction in which the overtones probe the interior.

\subsection{The contribution of the complex branch point}
\label{sec:branch}

The contour $\Gamma$ can be decomposed into steepest-descent paths of $e^{-\ts X}$: the two legs from the singularity, which make up the keyhole, and the paths through complex singular points, their thimbles~\cite{Witten:2010cx,Berry:1991but,Bleistein:1986book}. The singular points are branch points rather than saddles, so that each thimble is a Hankel-type loop. The crossover function on $\Gamma$, which we also write $J_\Gamma$, thus decomposes as
\begin{equation}
J_\Gamma=-J_{\rm key}+\sum_cJ_{\sigma_c}\,,
\label{eq:thimbledecomp}
\end{equation}
where the sum runs over the complex singular points whose thimbles the decomposition requires; we call these points caught. They need not be all the points that $\Gamma$ encloses. In the five-dimensional models the lower leg of the keyhole leaves $\sigma=0$, passes $\sigma=-i$ and ends on the sheet continued around it, in a direction that is not a valley of the physical sheet (figure~\ref{fig:stokes}(b)). The thimble of $\sigma=-i$ restores the physical valley, so that this point is caught, while $\sigma=+i$ is not. In four dimensions both legs end in the physical valleys and nothing is caught: $J_\Gamma=-J_{\rm key}$ to the accuracy of the computation.

The thimble of a caught point is determined by the local behaviour of the optical depth. Where $X'\simeq K(\sigma-\sigma_c)^\beta$ and the clock is regular with $c'(\sigma_c)=1$, as for $c=\sigma$ in the momentum channel,
\begin{equation}
J_{\sigma_c}\simeq C\,e^{-\ts X(\sigma_c)}\,\ts^{-\nu}\,,\qquad\nu=\frac{1}{1+\beta}\,,\qquad|C|=2|\sin\pi\nu|\,\Gamma(1+\nu)\Big(\frac{1+\beta}{|K|}\Big)^{\nu}\,,
\label{eq:thimbleamp}
\end{equation}
and in the mass channel, with $\mathcal T'\simeq K_m(\sigma-\sigma_c)^{\gamma_m}$, the power becomes $\nu_m=\nu(1+\gamma_m)$ and the amplitude $|C_m|$ acquires the factor $|K_m|/(1+\gamma_m)$, with $\nu_m$ in place of $\nu$ elsewhere. The thimble decays or grows with the rate $\re z$, where $z=e^{i\arg\ts}X(\sigma_c)$. For $\sigma=-i$ in EMD, $\beta=\frac25$ and $\nu=\frac57$; in STU, $\beta=\frac12$ and $\nu=\frac23$; in both $\re z>0$, so that the thimble is damped relative to the power-law terms, as above-barrier reflection is exponentially small when it comes from a complex singularity and a power law when it comes from a non-analytic point~\cite{Berry:1982lau}. Fits of $J_\Gamma+J_{\rm key}$ reproduce the predicted amplitudes in both channels to better than $10^{-3}$ (figure~\ref{fig:cardiogram}(c),(f) and table~\ref{tab:amplitudes}).

The first layer of the non-monotonicity belongs to the singularity alone. The keyhole term is the transform of the clock around $\sigma=0$, and its expansion at large $s$ starts with the final epoch, $J_{\rm key}\propto\ts^{-a_f}(1+w)$, with $a_f$ the exponent $a$ or $a_m$ of the final epoch. Here $w=w_0\,\ts^{-\vartheta_f}$ comes from the first non-integer correction to the Kasner power law of the clock. Then
\begin{equation}
a_{\rm eff}-a_f\simeq\vartheta_f\,\re w\,,
\label{eq:approach}
\end{equation}
so that the effective exponent approaches its final value from above when $\cos\arg w>0$ on the overtone ray, and from below otherwise. The phase of $w$ depends on the complex direction of $\ts$ on the overtone ray. It makes $\cos\arg w$ positive for EMD and STU in both channels and for the mass channel in four dimensions, which therefore overshoot, and negative for the four-dimensional momentum channel, which approaches from below. At the largest $s$ of figure~\ref{fig:cardiogram} this estimate reproduces the deviation from the final value to $10\%$ in all six cases. The four-dimensional brane, where nothing is caught, thus still dips in the momentum channel and overshoots in the mass channel (table~\ref{tab:budget}).

The second layer is the thimble of the caught point, which in EMD and STU accounts for most of the overshoot. Removing it, that is, keeping only the keyhole term, lowers the overshoot below $0.02$ in both channels of both models, a reduction by at least a factor of four (table~\ref{tab:budget}). The dip at small $s$ is not attributed in the same way. In the family~\eqref{eq:family} introduced below, the dip of the physical crossover function varies smoothly through the parameter value at which the point becomes caught, while that of the keyhole term drops abruptly there. Removing the thimble is therefore not a meaningful counterfactual for the dip.

\begin{table}[t]
\centering\footnotesize
\begin{tabular}{@{}lcccc@{}}
\toprule
 & \multicolumn{2}{c}{momentum channel} & \multicolumn{2}{c}{mass channel}\\
\cmidrule(lr){2-3}\cmidrule(l){4-5}
 & dip & overshoot & dip & overshoot\\
\midrule
EMD, physical contour & $0.021$ & $0.053$ & $0.004$ & $0.182$\\
EMD, keyhole term only & $0.000$ & $0.012$ & $0.005$ & $0.015$\\
STU, physical contour & $0.030$ & $0.143$ & $0.006$ & $0.461$\\
STU, keyhole term only & -- & $0.011$ & $0.003$ & $0.013$\\
4D (physical $=$ keyhole) & $0.012$ & -- & -- & $0.057$\\
\bottomrule
\end{tabular}
\caption{Extrema of the effective exponent $a_{\rm eff}=-\dd\ln|J|/\dd\ln s$ of the crossover functions in the double-scaling limit, on the overtone ray and for $0.005\le s\le80$: the largest dip below the exponent of the intermediate epoch and the largest overshoot above that of the final epoch. A dash means that the bound is not crossed, and $0.000$ that it is crossed by less than $5\times10^{-4}$. The keyhole term is the contribution of the singularity alone, eq.~\eqref{eq:thimbledecomp}.}
\label{tab:budget}
\end{table}

Which complex singular points does the contour catch? The steepest-descent paths from the singularity are the preimages of the ray $\arg X=-\arg\ts$ under the map $\sigma\mapsto X(\sigma)$, continued from the Lorentzian section. As the background or the direction of $\ts$ varies, a point $\sigma_c$ changes from not caught to caught when a leg runs into it, that is, when it lies on a Stokes line of the singularity,
\begin{equation}
\im\big[\ts\,\big(X(\sigma_c)-X(0)\big)\big]=0\,,\qquad\re\big[\ts\,\big(X(\sigma_c)-X(0)\big)\big]>0\,,
\label{eq:stokescrit}
\end{equation}
with $X(\sigma_c)$ continued along the same path as the leg. The argument assumes that no other branch point intervenes between the leg and $\sigma_c$ and that the valleys are those of the anti-Stokes geometry of section~\ref{sec:scaling}. When the leading power law $X\simeq\sigma^{p}/p$ of the final epoch holds out to $\sigma_c$, the criterion reduces to an angle rule: the point is caught when it lies beyond the direction in which the leg leaves $\sigma=0$. A caught point with $\re z>0$ is damped, and one with $\re z<0$ grows; the two cases are separated by the anti-Stokes line $\re z=0$.

The family
\begin{equation}
X'(\sigma)=\sigma^{2-2\beta}\,(1+\sigma^2)^{\beta}\,,\qquad c=\sigma\,,
\label{eq:family}
\end{equation}
which contains EMD at $\beta=\frac25$ and STU at $\beta=\frac12$ and whose final epoch has $a=1/(3-2\beta)$, tests both statements. For $\arg\ts=-3\pi/4$ its lower leg leaves $\sigma=0$ at the angle $-225^\circ/(3-2\beta)$ and crosses the direction of $\sigma=-i$ at $\beta=\frac14$, where $\sigma=-i$ also lies on the Stokes line~\eqref{eq:stokescrit}. For $\beta<\frac14$ the point is not caught and $J_\Gamma=-J_{\rm key}$; for $\beta>\frac14$ it is caught with the amplitude of eq.~\eqref{eq:thimbleamp}; and at $\beta=\frac34$ it crosses the anti-Stokes line and turns from damped to growing (table~\ref{tab:stokes}). In a family in which the two complex singular points are rotated away from the imaginary axis, eq.~\eqref{eq:rotfamily}, the angle rule and the Stokes line separate. At $\beta=0.2$ the catch of the point $-ie^{i\gamma}$ switches at the rotation angle $\gamma=4.459^\circ$, the Stokes-line value to the precision of the bisection, whereas the angle rule puts the switch at $3.462^\circ$ (appendix~\ref{app:thimble}). A growing caught point is no longer a correction to the keyhole term but eventually dominates it, which is the subject of section~\ref{sec:twocharge}.

\subsection{The scalar effective exponent}
\label{sec:scalar}

Hartnoll and Zhiboedov extracted an effective exponent from the high overtones of a massless scalar in the EMD brane~\cite{Hartnoll:2026vhu}. With $D_n=\partial\omega_n/\partial k^2$ at $k=0$ and their shifted label $N_n=n+\frac12+\frac{i}{2\pi}\ln2$, they form the discrete derivative $B_n=N_{n+1}D_{n+1}-N_nD_n$, which removes the analytic term of $D_n$, and the estimator $\alpha_n=-[\ln|B_{n+1}|-\ln|B_n|]/[\ln(n+1)-\ln n]$. Plotted against $\xi_n=|N_n|/N_Q\simeq s_n/2$, with $N_Q=|\Zp|/\pi\kappa$, it tends to $\frac23$ and $\frac{10}{11}$ in the two epochs but rises far above the final value in between, the cardiogram-like structure of their figure.

\begin{table}[t]
\centering\footnotesize
\begin{tabular}{@{}lcc@{}}
\toprule
 & overshoot above $\frac{10}{11}$ & undershoot below $\frac{10}{11}$ after the peak\\
\midrule
\multicolumn{3}{@{}l}{\emph{double-scaling limit, $0.064\le s\le80$}}\\
$\alpha_{\rm HZ}$, physical contour & $0.549$ & $0.243$\\
$\alpha_{\rm HZ}$, keyhole term only & $0.205$ & $0.006$\\
$\alpha_{\rm HZ}$, keyhole term $\times\,\mathcal N$ & $0.095$ & $0.054$\\
reduction without $\sigma=-i$ & $63$--$83\%$ & $78$--$97\%$\\
$\alpha_{\rm na}$, physical contour, $3\le s\le45$ & $0.014$ & $0.022$--$0.023$\\
\midrule
\multicolumn{3}{@{}l}{\emph{at the exact modes, $Q=0.2$ (in brackets $Q=0.3$)}}\\
$\alpha_n$ from the exact QNMs & $0.459$ $(0.413)$ & $0.233$ $(0.239)$\\
$\alpha_n$, physical contour & $0.444$ $(0.384)$ & $0.231$ $(0.235)$\\
$\alpha_n$, keyhole term only & $0.173$ $(0.145)$ & -- $(\text{--})$\\
$\alpha_n$, keyhole term $\times\,\mathcal N$ & $0.026$ $(0.000)$ & $0.077$ $(0.094)$\\
reduction without $\sigma=-i$ & $61$--$94\%$ $(62$--$100\%)$ & $67$--$100\%$ $(60$--$100\%)$\\
\bottomrule
\end{tabular}
\caption{The scalar cardiogram of the EMD brane: overshoot of the estimator above the final-epoch value $\frac{10}{11}$ and the undershoot after the peak. The upper block is the continuum estimator $\alpha_{\rm HZ}$ of eq.~\eqref{eq:alphaHZ} and the non-analytic exponent $\alpha_{\rm na}$ of eq.~\eqref{eq:alphana} in the double-scaling limit; the lower block evaluates the discrete estimator $\alpha_n$ of Hartnoll and Zhiboedov at the scaled frequencies of the exact modes. ``Keyhole term only'' replaces the reflection coefficient by the contribution of the singularity in its own normalization, ``keyhole term $\times\,\mathcal N$'' drops only the scattering by $\sigma=-i$ (appendix~\ref{app:scalar}); the reductions give the range spanned by the two. A dash means that the bound is not crossed.}
\label{tab:scalarbudget}
\end{table}

\begin{figure}[t]
\centering
\includegraphics[width=\linewidth]{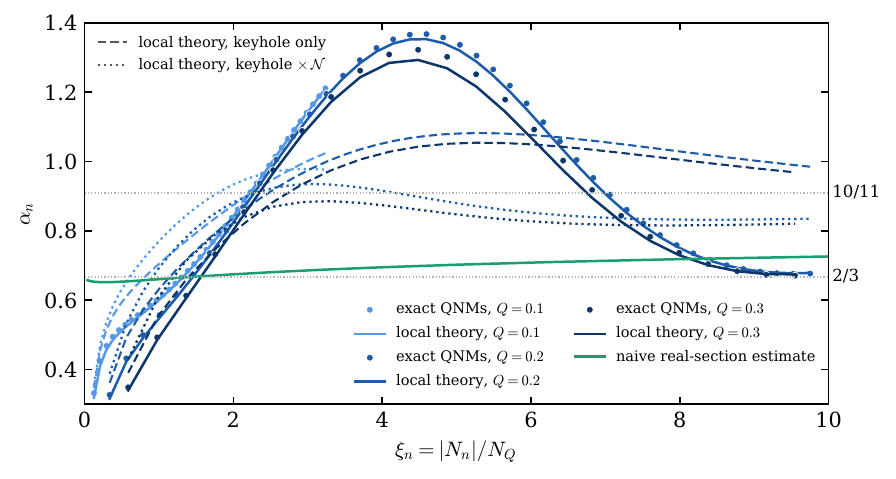}
\caption{The scalar cardiogram of the EMD brane: the estimator $\alpha_n$ of Hartnoll and Zhiboedov against $\xi_n=|N_n|/N_Q$. Points: exact modes at $Q=0.1$, $0.2$ and $0.3$; solid: the local theory on the physical contour at the same scaled frequencies; dashed and dotted: the local theory with the keyhole term only and with the keyhole term multiplied by the normalization $\mathcal N$ of appendix~\ref{app:scalar}; green (``naive real-section estimate''): the estimate from the local Kasner exponent of the clock on the Lorentzian section. The horizontal lines mark the exponents $\frac23$ and $\frac{10}{11}$ of the two epochs.}
\label{fig:scalar}
\end{figure}

In the double-scaling limit the scalar obeys the scaling-region equation of Hartnoll and Zhiboedov, which we solve on the physical contour with the sector construction of appendix~\ref{app:local}, as described in appendix~\ref{app:scalar}; we call its solution the local theory. The solution gives the reflection coefficient $R_s$ of the singular region and $G(s)=\partial_{\hat k^2}\ln R_s$, with $\hat k=\kappa_\ell k$, from which $\alpha_n$ follows at the $\ts_n$ of each mode. Figure~\ref{fig:scalar} compares it with the exact modes at three charges: the local theory reproduces the cardiogram to within $0.04$ in $\alpha_n$ at $Q=0.3$, and more closely at smaller charge, where the finite-charge corrections are smaller. The estimate from the local Kasner exponent of the scalar's clock on the Lorentzian section, by contrast, is nearly flat.

The size of the cardiogram comes from the estimator. Writing $G=g_0/s+G_{\rm na}(s)$, where the analytic term $g_0/s$ is the one that $B_n$ removes, the continuum version of $\alpha_n$ is
\begin{equation}
\alpha_{\rm HZ}=-\frac{\dd}{\dd\ln s}\ln\Big|\frac{\dd(sG)}{\dd s}\Big|=\re\alpha_c+\re\frac{1}{1-\alpha_c}\frac{\dd\alpha_c}{\dd\ln s}\,,\qquad\alpha_c=-\frac{\dd\ln G_{\rm na}}{\dd\ln s}\,,
\label{eq:alphaHZ}
\end{equation}
with $\alpha_c$ the complex local exponent of the non-analytic part. Near the final epoch $\alpha_c\simeq\frac{10}{11}$, and any variation of $\alpha_c$ is amplified by the gain $1/(1-\alpha_c)\simeq11$. The large gain reflects a near-resonance: the coefficient $g_1$ of the non-analytic term $g_1s^{-\alpha}$ is proportional to $\Gamma(\frac{1-\alpha}{2})/\Gamma(1-\frac{\alpha}{2})^3$ and has a pole at $\alpha=1$, so that near $\alpha=1$ the analytic and non-analytic coefficients $g_0$ and $g_1$ are large and nearly opposite, as $g_0/g_1\simeq0.78\,e^{0.98\pi i}$ shows (appendix~\ref{app:scalar}). The non-analytic exponent itself,
\begin{equation}
\alpha_{\rm na}=-\frac{\dd\ln|G_{\rm na}|}{\dd\ln s}\,,
\label{eq:alphana}
\end{equation}
with $g_0$ fitted at large $s$ (appendix~\ref{app:scalar}), overshoots $\frac{10}{11}$ by $0.014$ on $3\le s\le45$, against $0.55$ for the estimator, whose maximum on $0.064\le s\le80$ lies at $s\simeq9$, inside the same interval (table~\ref{tab:scalarbudget}). The variation of $\alpha_c$ that the gain amplifies is produced mainly by the caught point. Removing the scattering by $\sigma=-i$, in either of two prescriptions for normalizing the remaining keyhole term, removes at least $60\%$ of the overshoot of the estimator, in the double-scaling limit and at the exact modes alike (table~\ref{tab:scalarbudget}). The two prescriptions are defined comparisons that differ in the normalization of the keyhole term, and since the estimator is nonlinear the reductions are not additive shares of the overshoot. Most of the overshoot of the cardiogram therefore comes from the complex singular point $\sigma=-i$, amplified by an estimator with a large gain; it does not signal a non-monotonic clock.

\section{A complex mirror in the two-charge brane}
\label{sec:twocharge}

What happens when the caught point grows instead of decaying? The STU brane with two charges realizes this case. In the momentum channel the singularity of its final Kasner epoch does not reflect the massless fermion. A complex zero of one of its harmonic functions is caught with a growing thimble, which sets the overtone spacing and the boundary time of a complex mirror. Parts of this section overlap with the concurrent work~\cite{Oh:2026qcm}, which studies the stress-tensor channel, a massless scalar, of STU black branes with unequal R-charges. It finds that the quasinormal modes, the spectral function and the operator product expansion of that channel are controlled by different complex singular points. Where the results overlap, in the spacing of the overtones set by the zero of the smaller charge, they agree. The Dirac field, the crossover functions with the takeover at small charge ratio and the brane with equal charges are not treated there.

\subsection{How the complex zero sets the spacing}
\label{sec:zero}

The two-charge STU brane~\cite{Behrndt:1998jd,Cvetic:1999xp} has the metric
\begin{equation}
\dd s^2=-H^{-2/3}f\,\dd t^2+H^{1/3}\Big(\frac{\dd r^2}{f}+r^2\dd\vec x_\perp^{\,2}\Big)\,,\qquad H=H_1H_2=\Big(1+\frac{q_1}{r^2}\Big)\Big(1+\frac{q_2}{r^2}\Big)\,,
\label{eq:twocharge}
\end{equation}
with $f=r^2+q_1+q_2-(1+q_1+q_2)/r^2$, the horizon at $r=1$, and $q_1=\lambda q_2\le q_2$. Its temperature is $T=(2+q_1+q_2)/[2\pi\sqrt{(1+q_1)(1+q_2)}]$. Its interior ends in the Kasner epoch $p_t=p_i=\frac14$, which is conformally flat. The transverse clock is then linear in the optical depth, $a=1$, and its transform~\eqref{eq:hankel} vanishes. For $q_1q_2>0$ the derivatives $\dd x/\dd r$ and $\dd\ell_\perp/\dd r$ that follow from eq.~\eqref{eq:twocharge} are even and analytic at $r=0$, and $\dd x/\dd r$ does not vanish there, so that the clock is analytic in $x-x_s$ and no term of its expansion reflects either: the singularity does not reflect the massless fermion in the momentum channel, which sees it only through the complex singular points. The proper-time clock has $a_m=\frac43$, so that the mass channel keeps a term of the singularity. In the double-scaling limit, with $\sigma=r/\sqrt{q_2}$, the optical depth is $X(\sigma)=\int_0^\sigma\sqrt{(1+v^2)(\lambda+v^2)}\,\dd v$, with $\kappa=q_2^{3/2}/(1+q_1+q_2)$ and $c=\sigma$, and the zeros of $H_1$ and $H_2$ lie at $\sigma=\pm i\sqrt\lambda$ and $\pm i$. At equal charges they merge, $X=\sigma+\frac13\sigma^3$, and the momentum-channel crossover function is an Airy function,
\begin{equation}
J_k(\ts)=-2\pi i\,e^{2\pi i/3}\,\ts^{-1/3}\,\mathrm{Ai}\big(-e^{2\pi i/3}\ts^{2/3}\big)\qquad(\lambda=1)\,.
\label{eq:airy}
\end{equation}

The point that will matter is the zero of $H_1$ at $\sigma=-i\sqrt\lambda$. Its complex optical distance from the boundary is
\begin{equation}
Z_*=\Zp+\kappa\,X(-i\sqrt\lambda)=\Zp-i\kappa\,\mathcal A(\lambda)\,,\qquad\mathcal A(\lambda)=\int_0^{\sqrt\lambda}\sqrt{(1-v^2)(\lambda-v^2)}\;\dd v\,,
\label{eq:Zstar}
\end{equation}
in the double-scaling limit, with $\mathcal A(1)=\frac23$; the zero of $H_2$ lies at the same imaginary part of the optical distance, displaced by a real amount. At finite charge the double-scaling position is shifted at second order in the charge. The exact position follows from the tortoise integral from the singularity, $r=0$, along $r=-iv$ to the zero of $H_1$ at $r=-i\sqrt{q_1}$, with the square root positive along the path,
\begin{equation}
Z_*=\Zp-i\delta\,,\qquad\delta=\int_0^{\sqrt{q_1}}\frac{\sqrt{(q_1-v^2)(q_2-v^2)}}{(1+v^2)\,(1+q_1+q_2-v^2)}\,\dd v\qquad(q_1\le q_2)\,.
\label{eq:deltagen}
\end{equation}
At equal charges the integral is elementary,
\begin{equation}
\delta=\frac12\Big[\arctan\sqrt q-\frac{1}{\sqrt{1+2q}}\,\mathrm{artanh}\sqrt{\frac{q}{1+2q}}\,\Big]\qquad(q_1=q_2=q)\,,
\label{eq:delta}
\end{equation}
and reduces to $\kappa\mathcal A$ at small $q$.

The zero of $H_1$ is caught at every charge ratio we examined. At equal charges this is analytic: the large-$s$ form of eq.~\eqref{eq:airy} contains its thimble. For the ratios computed between $0.005$ and $0.99$ it is numerical: the decomposition~\eqref{eq:thimbledecomp} with the thimbles of all four complex singular points reproduces the computed $J_\Gamma$ to the accuracy of the computation, with coefficient one for $\sigma=-i\sqrt\lambda$. For smaller $\lambda$ the problem near the zero becomes independent of $\lambda$ after rescaling, and the zero remains caught as $\lambda\to0$ (appendix~\ref{app:twocharge}). Its rate is $\re z=-\mathcal A/\sqrt2<0$: the thimble grows, and at large $s$ it dominates both channels. Its amplitude follows eq.~\eqref{eq:thimbleamp} with $\nu=\frac12$ at equal charges and $\nu=\frac23$ otherwise in the momentum channel, and $\nu_m=\frac23$ and $\frac79$ in the mass channel (table~\ref{tab:amplitudes}). At unequal charges these exponents apply once $s\mathcal B\gg1$, where $\mathcal B$ is the real distance in $X$ between the zeros of $H_1$ and $H_2$ (appendix~\ref{app:twocharge}); since $\mathcal B$ vanishes as the charges become equal, the overtones that resolve the two zeros lie ever higher.

Once the thimble dominates, the logarithm in eq.~\eqref{eq:QCds} contains $-\ts_nX(-i\sqrt\lambda)=2i\omega_n(Z_*-\Zp)$, which combines with the phase $e^{2i\omega\Zp}$ into $e^{2i\omega Z_*}$. The overtones are then spaced as if the field were reflected at the zero instead of the singularity,
\begin{equation}
\frac{\dd y_n}{\dd n}=\frac{\Zp}{Z_*}\Big(1-\frac{i\nu}{2\pi n}\Big)+\dots\,,
\label{eq:spacing}
\end{equation}
so that the spacing of the frequencies tends to $\pi/Z_*$, as found for the stress-tensor channel in the concurrent work~\cite{Oh:2026qcm}, which describes the same phenomenon as a reflection by the complex singular point. After rescaling the frequencies by the optical distance to the mirror, $\omega_nZ_*/\pi=n-(i\nu/2\pi)\ln n$ up to a constant and terms that vanish at large $n$, so that the logarithmic term measures the branch exponent $\nu$ of the zero and not a Kasner exponent: neither $\nu=\frac12$ nor $\frac23$ is the exponent $a=1$ of the final epoch. In $y_n$ itself the coefficient of $\ln n$ in $2\pi\im y_n$ is $-\nu\re(\Zp/Z_*)$, and in the mass channel $\nu_m$ takes the place of $\nu$. Figure~\ref{fig:twocharge} tests both features on exact spectra: in~(a) $2\pi\im y_n$ follows the first-order condition with the growing crossover function, and in~(b) the imaginary part of the boundary time read from the spacing, with the logarithmic term removed, approaches that of the mirror (section~\ref{sec:mirror}). Appendix~\ref{app:twocharge} compares the spacing itself with eq.~\eqref{eq:spacing}. These statements concern the overtones along the oblique ray, where $\re\omega_n\gg T$, and rest on the anti-Stokes topology and the contour assumed in section~\ref{sec:QC}. For $\chi=\pm\pi/2$ the brane also has purely damped modes on the imaginary axis, for example at $\omega/\pi T=-17.7065\,i$ for $q_1=q_2=0.3$ and $k=\pi T/4$; they are not treated here.

\subsection{Finite-charge spectra and the boundary time}
\label{sec:mirror}

The exact position of the zero, eq.~\eqref{eq:deltagen}, corrects the double-scaling limit. Substituting it for the double-scaling position in the improved condition removes residuals that otherwise grow linearly with $n$, and the spectra then follow eq.~\eqref{eq:improved} with the crossover function of the two-charge brane (appendix~\ref{app:twocharge}).

For $\im y_n$ the limits of small charge ratio and high overtone do not commute. The growth rate $\mathcal A/\sqrt2$ is linear in $\lambda$ at small $\lambda$, so that an arbitrarily small charge $q_1$, whose zero remains caught as $\lambda\to0$ (appendix~\ref{app:twocharge}), takes over at $s\gtrsim1/\lambda$, that is for $n\gtrsim|\Zp|/2\pi\kappa\lambda$. Beyond this point $\im y_n$ departs from the one-charge spectrum at order one and grows linearly in $n$, although $\pi/Z_*$ tends to $\pi/\Zp$ as $\lambda\to0$. The asymptotics of the one-charge brane are therefore not generic among branes with two charges. A spectrum at small charge ratio confirms the takeover: its $2\pi\im y_n$ turns around within a factor of two of the estimate and then rises, whereas the one-charge prediction keeps decreasing (appendix~\ref{app:twocharge}). This takeover differs from the instability of overtones under small-scale perturbations of the potential revealed by pseudospectra~\cite{Jaramillo:2020tuu}, also for holographic quasinormal modes~\cite{Arean:2023ejh}: here the perturbation is small and smooth on the exterior, and acts through the complex singular point that it adds near the singularity.

\begin{figure}[t]
\centering
\includegraphics[width=\linewidth]{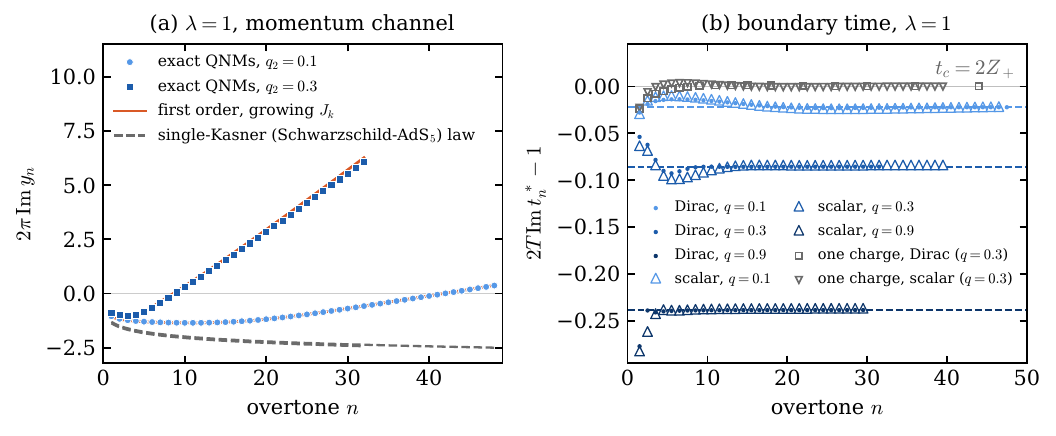}
\caption{The two-charge brane at equal charges. (a)~$2\pi\im y_n$ of the exact momentum-channel modes at $q_2=0.1$ and $0.3$, the first-order condition with the growing crossover function~\eqref{eq:airy} and the zero at its double-scaling position, and the single-Kasner law of the intermediate epoch. (b)~The boundary time $2T\im t^*_n-1$ read from neighbouring modes, eq.~\eqref{eq:tstarreading}, for the Dirac momentum channel and the scalar at three values of $q=q_1=q_2$, with the predictions $-4\delta T$ (dashed); grey: the one-charge brane, whose readings converge to the bounce time $t_c=2\Zp$.}
\label{fig:twocharge}
\end{figure}

\begin{figure}[t]
\centering
\includegraphics[width=0.5\linewidth]{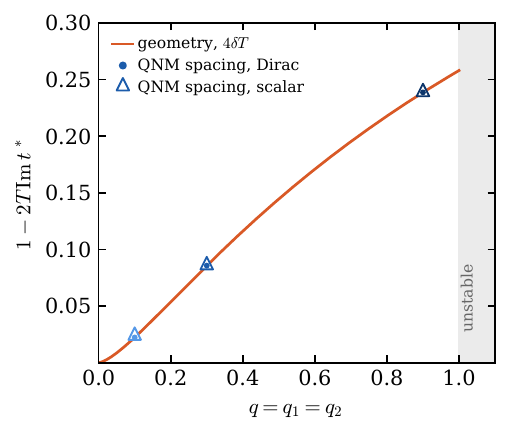}
\caption{The shift $1-2T\im t^*=4\delta T$ of the boundary time of the mirror at equal charges $q=q_1=q_2$: the geometry, eq.~\eqref{eq:delta}, against the readings of the overtone spacing at the highest computed modes of the Dirac momentum channel and of the scalar (table~\ref{tab:tstar}). The grey band is outside the thermodynamically stable region.}
\label{fig:mirror}
\end{figure}

The spacing defines a complex boundary time, $t^*=2Z_*$, twice the complex optical distance from the boundary to the zero of $H_1$. For a spacelike singularity reached through a single horizon, the null geodesic that bounces off the singularity returns at $t_c=2\Zp$, with $\im t_c=1/2T$~\cite{Fidkowski:2003nf,Festuccia:2005pi}. The mirror lies closer to the real axis,
\begin{equation}
\im t^*=\frac{1}{2T}-2\delta\,,\qquad1-2T\im t^*=4\delta T\,,
\label{eq:tstar}
\end{equation}
so that its boundary time is shifted from the bounce time by $4\delta T$ in units of $1/2T$. The shift grows with the charges; figure~\ref{fig:mirror} shows it at equal charges up to the edge $q_1=q_2=1$ of the thermodynamically stable region $q_1+q_2<2$~\cite{Cvetic:1999rb,Son:2006em}.

The location of the mirror is a property of the geometry. The high-frequency structure of a wave equation in this background is governed by the tortoise map, and $\dd x/\dd r=\sqrt{H}/f$ vanishes exactly at the zeros of $H_1$ and $H_2$. The type of field enters only through the reflection coefficient, which for the Dirac field comes from a branch point and for the scalar from a turning point, so that whether the mirror dominates a spectrum must be checked field by field. The boundary time read from the spacing of computed spectra confirms it for both Dirac channels, two boundary conditions and two values of the momentum, and for the scalar (table~\ref{tab:tstar} and figure~\ref{fig:twocharge}(b)). In the momentum channel at equal charges the readings at the highest computed modes agree with eq.~\eqref{eq:tstar} to about $10^{-4}$. In the mass channel, at unequal charges and for the scalar they converge more slowly, for reasons identified in appendix~\ref{app:twocharge}, and in the one-charge controls they converge to $t_c$ instead.

\section{What the spectrum determines}
\label{sec:inverse}

The previous sections computed the spectrum from the interior. We now ask the inverse question: what can a single computed spectrum tell about the interior, with and without a model of the transition?

\subsection{Inferring parameters in a known family}
\label{sec:params}

\begin{table}[b]
\centering\footnotesize
\begin{tabular}{@{}lcccccc@{}}
\toprule
 & \multicolumn{2}{c}{first order (\%)} & \multicolumn{2}{c}{improved (\%)} & \multicolumn{2}{c}{implied charge}\\
\cmidrule(lr){2-3}\cmidrule(lr){4-5}\cmidrule(l){6-7}
spectrum & $\delta\kappa/\kappa$ & $\delta\varepsilon/\varepsilon$ & $\delta\kappa/\kappa$ & $\delta\varepsilon/\varepsilon$ & from $\kappa$ & from $\varepsilon$\\
\midrule
EMD, $Q=0.03$ & $+1.30$ & $+0.52$ & $-0.11\pm0.06$ & $-0.04\pm0.02$ & $0.02998$ & $0.02997$\\
EMD, $Q=0.1$ & $-1.62$ & $-0.73$ & $-0.22\pm0.10$ & $-0.10\pm0.05$ & $0.09984$ & $0.09979$\\
EMD, $Q=0.3$ & $-3.25$ & $-1.28$ & $-1.69\pm0.31$ & $-0.77\pm0.14$ & $0.2962$ & $0.2944$\\
STU, $q=0.03$ & $+1.31$ & $+0.49$ & $-0.09\pm0.05$ & $-0.04\pm0.02$ & $0.02998$ & $0.02998$\\
STU, $q=0.1$ & $-1.94$ & $-1.17$ & $-0.26\pm0.05$ & $-0.14\pm0.03$ & $0.09982$ & $0.09970$\\
STU, $q=0.3$ & $-2.66$ & $-0.91$ & $-1.46\pm0.29$ & $-0.70\pm0.12$ & $0.2966$ & $0.2946$\\
4D, $q=0.03$ & $+29$ & $+6.5$ & $-0.07\pm0.06$ & $-0.02\pm0.02$ & $0.02999$ & $0.02999$\\
4D, $q=0.1$ & $+3.9$ & $+1.4$ & $-0.02\pm0.03$ & $-0.006\pm0.007$ & $0.09999$ & $0.09999$\\
4D, $q=0.3$ & $+6.9$ & $+2.6$ & $+0.29\pm0.09$ & $+0.10\pm0.03$ & $0.3005$ & $0.3008$\\
4D, $q=0.6$ & $-30$ & $-11$ & $+3.6\pm1.7$ & $+1.2\pm0.5$ & $0.613$ & $0.623$\\
\bottomrule
\end{tabular}
\caption{Single-spectrum inversion for the optical depth $\kappa$ and the clock normalization $\varepsilon$ of the transition, momentum channel. First order: eq.~\eqref{eq:QCds} fitted to all computed modes from $n=3$. Improved: eq.~\eqref{eq:improved} with a free coefficient $c_\vartheta$, fitted to $n\ge6$ (up to $n=48$ for charge $0.03$, $64$ in five and $56$ in four dimensions); the uncertainty is half the spread over the windows of appendix~\ref{app:fits-inversion}. The implied charges invert $\kappa$ and $\varepsilon$ separately; their uncertainties are of order $10^{-4}$ or smaller for charges up to $0.1$, of order $10^{-3}$ at $0.3$ and of order $10^{-2}$ at $0.6$.}
\label{tab:inversion}
\end{table}

Within a family of backgrounds that share one crossover function, the improved condition~\eqref{eq:improved} depends on the transition only through the optical depth $\kappa$ and the clock normalization $\varepsilon$, besides the known horizon term. A single spectrum then determines both, provided its overtones resolve the departure of the crossover function from a single power law; within one epoch only the combination $\varepsilon\kappa^{-a}$ enters. Fitted to the exact momentum-channel modes with $\Zp$ held fixed, it fixes $\kappa$ and $\varepsilon$ to a few tenths of a percent for charges up to $0.1$ in all three models (table~\ref{tab:inversion}). At larger charge, where the corrections of order $Q^2$ ($q^3$ in four dimensions) to the double-scaling limit grow, the bias reaches the percent level. The charges implied by $\kappa$ and by $\varepsilon$ separately agree with each other and with the charge of the background to the same accuracy, a consistency check that the fit does not impose.

The first-order condition misses $\kappa$ by a percent or more even at small charge. The difference persists when the window and the horizon term are the same for both conditions, so that it comes from the resummation of the local scattering. Appendix~\ref{app:fits-inversion} quantifies this and the sensitivity of the inversion to the horizon term and to fitting $\Zp$ from the same spectrum.

\subsection{The first-order ambiguity of the clock}
\label{sec:nomodel}

At first order, and without a model, the spectrum does not give the clock on the real interior. The effective exponent of section~\ref{sec:crossover} is not the local Kasner exponent at any monotonic depth. Compared at the depth $X=1/s$, the local Kasner exponent $\dd\ln c/\dd\ln X$ of the clock on the Lorentzian section, or $\dd\ln\mathcal T/\dd\ln X$ in the mass channel, differs from the effective exponent $a_{\rm eff}(s)$ of the physical crossover function by up to $17\%$ and $27\%$ in the momentum and mass channels of EMD and by up to $35\%$ and $61\%$ in those of STU. With the overtone--depth map of Hartnoll and Zhiboedov taken with unit prefactor, $X=2/s$, the differences are $20\%$, $30\%$, $40\%$ and $65\%$. For EMD the keyhole term accounts for $41\%$ of the difference at the peak of the effective exponent, $s\simeq9$, and for $84\%$ at $s=20$, so that the thimble of the caught point accounts for most of it near the peak and the keyhole term further out.

Even the full crossover function, known along the whole overtone ray, does not determine the clock. Along the two sides of the branch cut that $\Gamma$ encloses, $J(\ts)$ is the Laplace transform in $X$ of the discontinuity of $\dd c/\dd X$ across the cut. For a transform known exactly, in a class of functions in which the Laplace transform can be inverted, $J$ fixes this discontinuity, but any part of the clock that is analytic in the region enclosed by $\Gamma$, and whose contribution decays at the ends of $\Gamma$, has no discontinuity and drops out. Adding $0.3(1-e^{-X})$ to the STU clock, for example, shifts its local Kasner exponent on the Lorentzian section by up to $0.04$ but leaves $J$ unchanged for $s>1/\sqrt2$, where the added term decays along the contour. This non-uniqueness makes no use of the field equations: it is an ambiguity of clock functions, which the field equations of a given model may remove. The overtones therefore depend on the clock only through its singular structure along $\Gamma$, at first order. A computed spectrum adds the limits of a finite range, discrete sampling, numerical accuracy and perturbative truncation, and the continuation of an inverse Laplace transform is ill-conditioned.

What can be recovered without a model are precisely these singular data. The ends of the spectra of the two channels give the exponents of the epochs that the overtones resolve, through eq.~\eqref{eq:kasnerinverse} when the singularity generates the leading reflection (section~\ref{sec:single}), and the spacing gives $\Zp$, or $Z_*$ when a growing thimble dominates. The exponents of the epochs and the complex optical distance to the singularity, or to a zero whose thimble dominates, are thus accessible; the clock on the real interior between them is not.

\section{Discussion}
\label{sec:discussion}

High-overtone Dirac quasinormal modes probe two clocks behind the horizon of an asymptotically AdS black brane. A neutral, minimally coupled fermion propagates freely at $k=m=0$. At zero mass, momentum probes the transverse optical length $\ell_\perp$, the coordinate distance light can travel along the brane before reaching the singularity. At zero momentum, mass probes the proper time $\tau$ remaining along a comoving worldline. In either channel the first-order reflection amplitude from the singular region is proportional to a Laplace--Stieltjes transform of the clock. Analytic continuation of the exterior boundary-value problem fixes the contour of integration. The logarithm of the amplitude enters the quantization condition.

In a single Kasner epoch, both clocks are powers of the remaining optical depth. Write $y_n=\omega_n Z_+/\pi$, where $Z_+$ is the complex optical distance from the boundary to the spacelike singularity. When this singularity supplies the leading reflection in both channels, the coefficients of $-\ln n$ in $2\pi\im y_n$ are the clock exponents themselves,
\[
a=\frac{1-p_i}{1-p_t}\quad(m=0)\,,\qquad a_m=\frac{1}{1-p_t}\quad(k=0)\,.
\]
The two slopes determine $p_t$ and $p_i$ independently of any Kasner relation. The momentum channel reproduces the Schwarzschild--AdS result of Arnold and Szepietowski~\cite{Arnold:2013gka}. For scalar probes, the corresponding powers $2a$ and $2a_m$ can be extracted from derivatives of $\omega_n$ with respect to $k^2$ and $m^2$~\cite{Hartnoll:2026vhu,Xiao:2026pir}.

Across a Kasner transition, the spectral exponent can exceed the local clock slope at every real depth. In the one-charge branes the crossover is governed by $s=2\kappa|\omega_n|$, where $\kappa$ measures the optical depth from the transition region to the singularity. In the small-charge, high-overtone limit at fixed $s$, the logarithmic slopes of both clocks vary monotonically with depth. In the five-dimensional STU brane the transverse-clock slope rises from $1/3$ to $1/2$ toward the singularity. The upper bound also holds at the finite charge $q=0.3$ of figure~\ref{fig:overview}. There the momentum-channel frequencies at $k=\pi T/4$ give an effective exponent of $0.625$ at $n=12$ and $0.508$ at $n=56$.

In the double-scaling limit the contour encloses a cluster of branch points near the spacelike singularity. The singularity alone can produce an overshoot because corrections to the Kasner power law acquire phases at complex frequency. In the five-dimensional one-charge STU and Einstein--Maxwell--dilaton (EMD) branes, an additional complex branch point accounts for most of the excess. Its local branch structure fixes the leading amplitude. A Stokes-line criterion determines when the point contributes, provided no other branch point intervenes. In the EMD brane the same point contributes to the scalar response. The estimator of Hartnoll and Zhiboedov~\cite{Hartnoll:2026vhu} amplifies this term, accounting for most of the overshoot in their scalar ``cardiogram''. Complex singularities also enter the asymptotic spectra of dilatonic and regular black holes~\cite{Xiao:2026pir,Shi:2026cfq,Lan:2022qbb,Chen:2026efa,DellaRocca:2026vmu}.

In the five-dimensional two-charge STU brane, the contribution from a complex zero of the harmonic function associated with the smaller charge $q_1$ grows along the oblique overtone ray. The zero acts as a mirror at complex optical distance $Z_*$ from the boundary. On this branch the spacing tends to $\pi/Z_*$ in both Dirac channels and in the scalar spectrum studied here. The logarithmic drift of the rescaled Dirac frequencies $\omega_n Z_*/\pi$ then measures the channel-dependent branch exponent at the zero. The small-charge-ratio analysis indicates that even an arbitrarily small $q_1>0$ controls this branch at sufficiently large $n$. The mirror time $t^*=2Z_*$ satisfies $\im t^*<\im(2Z_+)=1/(2T)$, where $2Z_+$ is the boundary return time for a null ray that bounces off the spacelike singularity. Here the shift arises in a classical geometry with a single horizon. Inner horizons~\cite{Ceplak:2025dds} and finite-coupling effects~\cite{Dodelson:2025jff} produce related shifts in other settings.

Within a specified one-charge family, a single momentum-channel spectrum can determine both the transition depth and the transverse-clock normalization if the overtones resolve the departure from a pure power law. Recovering the full clock profile requires more information. Even an exact, invertible first-order transform fixes only the discontinuity of the clock derivative across the enclosed cut in the optical-depth plane. An addition to the clock that is analytic throughout the enclosed region integrates to zero if its weighted derivative decays at both ends of the contour. Whether the field equations of a given model remove this freedom and fix the clock on the real interior remains open.

The quantization condition assumes an anti-Stokes line from the AdS boundary to the singular region. We traced this line in the exact EMD geometry, and the computed spectra support the same topology in the other backgrounds. At finite $n$, the horizon gives the leading correction to the transverse-clock transform for neutral scalar matter unless a matter contribution decays more slowly. In the double-scaling limit, local scattering can be resummed in the momentum channel. Corrections quadratic in charge in five dimensions and cubic in four limit the accuracy of the parameter fits. In the mass channel, second-order scattering samples the entire exterior, so our analytic treatment stops at first order.

For a charged fermion, minimal gauge coupling shifts $\omega$ to $\omega+q_\Psi A_t$ and preserves transparency at $k=m=0$. A Pauli coupling, present for some supergravity fermions~\cite{DeWolfe:2011aa}, produces reflection in this limit through a clock built from the radial electric field. Higher-spin fields and gravitational perturbations could test how the dominant reflector depends on the probe. The spin-$3/2$ asymptotics in Schwarzschild--AdS provide a fermionic benchmark~\cite{Arnold:2013zva}. Corrections in $\alpha'$ or $1/N$ may also smooth the singular structure probed by the classical spectrum~\cite{Dodelson:2025jff}.

A uniform asymptotic treatment of the two-charge brane could follow the spectrum as the harmonic-function zeros coalesce near equal charges. Three-charge STU branes would test whether a complex reflector still controls the spectrum in the presence of an inner horizon and a timelike singularity~\cite{Oh:2026qcm,Chakravarty:2026fdm}. For a sequence of Kasner epochs, as in Belinski--Khalatnikov--Lifshitz evolution~\cite{Hartnoll:2026vhu,Bini:2008qg}, it remains to determine whether the crossover functions of successive transitions compose and which branch points contribute to the spectrum.

\paragraph*{Note added.} As this work was being completed, Oh~\cite{Oh:2026qcm} obtained the high-overtone spacing in the stress-tensor channel of STU branes with unequal R-charges. In the two-charge case, both analyses identify the complex zero associated with the smaller charge as the point that sets the spacing.

\acknowledgments
We would like to thank Sera Cremonini and Jun Nian for discussions. The work of X.L. is supported in part by the NSF grant PHY-2609419. The work of Z.X. is supported in part by the NSFC under grants No.~12375067 and No.~12547104.

\paragraph*{AI assistance.}
The authors used several large language models (Codex Astra, Claude Opus) to assist with writing, editing, and checking calculations in this paper. The authors have carefully reviewed all such contributions and take full responsibility for the content, accuracy, and conclusions of the work.

\appendix
\section{Exterior modes and single-epoch benchmarks}
\label{app:numerics}

\subsection{Exact quasinormal modes}
\label{app:qnm}

The exact modes solve eq.~\eqref{eq:diracx}, with the conditions~\eqref{eq:bcs}, as a two-point connection problem in the radial coordinate $r$ of each background; for the STU, two-charge and four-dimensional branes, whose boundary lies at $r\to\infty$, the series here and in appendix~\ref{app:contour} are written in $1/r$, which runs from $0$ at the boundary to $1$ at the horizon. At the horizon we expand the infalling solution in a Frobenius series in $\sqrt{r_h-r}$, with the prefactor $(r_h-r)^{-i\omega/4\pi T}$ that represents $e^{i\omega x}$. At the boundary we expand the regular solution in a Taylor series, starting from $\phi\propto(e^{i\chi},1)$ in the momentum channel and from $\phi\propto r^m(1,1)$ in the mass channel. A mode is a zero of the determinant of the two solutions at a matching point $r_1$. In the momentum channel we place $r_1$ at $|r_1-r_b|=\frac12$ in the direction $-\arg\omega$, along which the two WKB solutions have comparable size; in the mass channel the horizon series converges only inside the unit disc around $r_h$, and we use the direction $-0.6\arg\omega$ instead. The series are truncated after $2.6|\omega|+110$ terms in the momentum channel and $3.5|\omega|+200$ in the mass channel, in units in which the horizon or the boundary radius is one, and the arithmetic uses $40$ to $110$ digits. Roots are found by the secant method from the first-order prediction of the same mode, which also fixes the labels $n$ by continuity along the first-order tower.

Each spectrum was checked by re-solving its highest modes with larger truncation and precision and at a second matching point. The stored modes agree with these re-solves to $2\times10^{-9}$ in relative terms for the one-charge and single-epoch spectra; for the highest two-charge modes the difference is at most $8\times10^{-6}$ in $2\pi\im y_n$ and $\re y_n$. From $n=40$ on, the smaller momentum-channel truncation errs by up to $1.3\times10^{-4}$ in $2\pi\im y_n$. The five-dimensional modes $n=40$ and $48$ were therefore re-solved with $4|\omega|+110$ terms and $60$ digits, and the modes with $n\ge56$ were computed with about $4|\omega|$ terms; re-solving the modes $n=64$ and $80$ of the EMD spectrum at $Q=0.1$ with about $6|\omega|$ terms and $110$ digits reproduces them to $2\times10^{-16}$. Independently written solvers reproduce sample stored modes to $10^{-15}$, the series solutions substituted back into the radial equation at $110$ digits leave residuals below $10^{-23}$, and the EMD and STU solvers agree at zero charge. Three benchmarks, all of whose printed digits are significant, are $\omega_{10}/\pi T=18.22086-31.59245\,i$ for Schwarzschild-AdS$_4$ at $k=\pi T$, $\omega_{16}/\pi T=32.41367-34.64554\,i$ for EMD at $Q=0.1$, and $\omega_{16}/\pi T=34.4261-42.1070\,i$ for the two-charge brane at $q_1=q_2=0.3$, the last two at $k=\pi T/4$.

The single-epoch spectra cover $3\le n\le60$. The momentum-channel spectra of the one-charge branes reach $n=32$ at charge $0.01$, $n=48$ at $0.03$ and $n=64$ at $0.1$ and $0.3$ in five dimensions (EMD at $Q=0.1$ to $n=80$), and $n=56$ in four dimensions; the mass channels reach $n=32$, at $Q,q=0.3$ far enough to cover $s\le22$. The two-charge spectra reach $n=32$ to $48$, and $n=80$ at $\lambda=0.05$. For Schwarzschild-AdS$_4$ the labels are those of eq.~\eqref{eq:singleKasner}; for EinSV1 and EinSV2 the mass-channel constant $\re y_n-n$ is taken in $[1,2)$ rather than $[0,1)$, a relabelling $n\to n-1$ that leaves the fitted exponents within the uncertainties of table~\ref{tab:single}.

The massless scalar of section~\ref{sec:scalar} is computed in the same way, for the EMD brane at $Q=0$, $0.03$, $0.1$, $0.2$ and $0.3$ ($n\le40$, $40$, $40$, $45$ and $26$). The derivative $D_n=\partial\omega_n/\partial k^2$ at $k=0$ is a central difference in $k^2$ with step $10^{-10}$; the local theory of section~\ref{sec:scalar} evaluates the corresponding derivative with the step $3\times10^{-3}$. The solver reproduces the lowest Schwarzschild-AdS$_5$ mode $\omega/2\pi T=1.559726-1.373338\,i$~\cite{Starinets:2002br}, and an independent solver, with Frobenius series at both ends joined by a chain of Taylor expansions along the real axis, reproduces the modes $41\le n\le45$ at $Q=0.2$ to $2\times10^{-18}$ in $\omega$ and $2\times10^{-14}$ in $D_n$.

\subsection{Single-epoch fits}
\label{app:fits-single}

The fits of table~\ref{tab:single} use $2\pi\im y_n=-a\ln n+2\pi\mathcal C+\sum_pc_pn^{-p}$, where the powers $p$ are those that eq.~\eqref{eq:QC} and the clock predict: $2a$ from the second-order remainder, $1$ from the boundary term and the analytic second-order term, $2(p_i-p_t)/(1-p_t)$ from the horizon in both channels (section~\ref{sec:single}), and their sums up to the truncation $p_{\max}=\frac32$ or $2$. For EinSV1 the term $\frac{10}{37}r^2$ of the blackening function $f$ adds the matter power $n^{-3/4}$ in the mass channel; without it the fit gives $a_m=0.8760\pm0.0022$. The central value uses the window $n\ge10$ and all listed powers, and the spread runs over $n_{\min}=6$, $10$, $14$, $18$ and the two truncations. The fitted coefficients are consistent with the clock: at $k=\pi T$ in Schwarzschild-AdS$_4$, $|\delta y_n|\,|\omega_n|^{2a}$ of the residual of the first-order condition is constant to $1\%$ for $6\le n\le60$, and halving the coupling divides the corresponding quantity by $3.98$ to $4.00$ for $n\ge20$ in both channels, the scaling of a second-order remainder. Halving $k$ or $m$ shifts $\im y_n$ at the highest overtones by $0.1101$ to $0.1166$, against $\ln2/2\pi=0.1103$, the shift that the factor $g$ inside the logarithm of eq.~\eqref{eq:singleKasner} predicts. In the EinSV2 mass channel the horizon term decays only as $n^{-1/2}$, and $\re y_n-n$ approaches its predicted limit, $0.279$ modulo one, from below, reaching $0.2653$ at $n=60$.

The fits of the complex condition (the column ``complex fit'' of table~\ref{tab:single}) take $y_n-n=\gamma-(ia/2\pi)\ln y_n+\sum_pc_py_n^{-p}$ with real $a$ and complex $\gamma$, $c_p$, fitted to the real and imaginary parts with equal weights. They contain the implicit logarithms of the form $(\ln n)/n^{p+1}$ and $(\ln n)^2/n^2$ that iterating eq.~\eqref{eq:singleKasner} generates, reproduce the predicted constants of Schwarzschild-AdS$_4$ and EinSV1 to $3\times10^{-7}$, and reduce the largest deviation of an exponent, in the mass channel of EinSV2, to $0.3\%$. A fit with $\Zp$ free returns, for Schwarzschild-AdS$_4$, $\Zp$ to $3\times10^{-8}$ and $a$ between $0.24999$ and $0.25000$. The difference of the two fitted exponents tests the Kasner relation: $a_m-a$ is $0.4999$, $0.4997$ and $0.509$ for the three backgrounds, against $\frac12$.

\section{Contours and local scattering}
\label{app:contours}

\subsection{The contour of the first-order integral}
\label{app:contour}

\begin{table}[t]
\centering\footnotesize
\begin{tabular}{@{}lcccc@{}}
\toprule
background & $y=\omega\Zp/\pi$ & $s$ & contour $\Gamma$ & keyhole\\
\midrule
EMD, $Q=0.01$ & $3.5$ & $0.020$ & $5.4\times10^{-3}$ & $0.37$\\
 & $30.5$ & $0.17$ & $3.0\times10^{-4}$ & $0.36$\\
EMD, $Q=0.1$ & $3.5$ & $0.59$ & $4.6\times10^{-3}$ & $0.28$\\
 & $10.5$ & $1.8$ & $8.1\times10^{-4}$ & $0.19$\\
 & $30.5$ & $5.1$ & $2.5\times10^{-4}$ & $0.067$\\
 & $60.5$ & $10.2$ & $2.1\times10^{-4}$ & $0.015$\\
STU, $q=0.1$ & $3.5$ & $0.58$ & $4.3\times10^{-3}$ & $0.36$\\
 & $10.5$ & $1.7$ & $6.5\times10^{-4}$ & $0.27$\\
 & $30.5$ & $5.1$ & $2.2\times10^{-4}$ & $0.12$\\
two charges, $q_2=0.1$, $\lambda=0.2$ & $3.5$ & $0.57$ & $4.1\times10^{-3}$ & --\\
 & $10.5$ & $1.7$ & $6.3\times10^{-4}$ & --\\
 & $30.5$ & $5.0$ & $4.5\times10^{-4}$ & --\\
two charges, $q_2=0.1$, $\lambda=0.05$ & $3.5$ & $0.58$ & $4.3\times10^{-3}$ & --\\
 & $10.5$ & $1.7$ & $6.2\times10^{-4}$ & --\\
 & $30.5$ & $5.0$ & $2.1\times10^{-4}$ & --\\
\bottomrule
\end{tabular}
\caption{Test of the contour on the exact first-order integral, eq.~\eqref{eq:bornasym}: relative difference $|I/I_{\rm asym}-1|$ between the integral over the real exterior and its asymptotic form, with the crossover function on the physical contour $\Gamma$ or on the keyhole around the singularity alone. The frequencies are real multiples of $\pi/\Zp$, so no QNM data enter. A dash means not computed.}
\label{tab:born}
\end{table}

The exact first-order integral~\eqref{eq:Born} is computed on the real exterior with a Taylor series from the boundary and a series from the horizon, $\int\dd r\,(r_h-r)^{\beta_h+j}$ with $\beta_h=-\frac12-i\omega/2\pi T$, whose term-by-term integration continues $I(\omega)$ analytically below $\im\omega=-\pi T$. The frequencies are $\omega=\pi y/\Zp$ with real $y$, on the overtone ray, so that no quasinormal frequency enters the test, and the arithmetic uses $50$ to $107$ digits. Table~\ref{tab:born} compares $I$ with eq.~\eqref{eq:bornasym}. On the contour $\Gamma$ the relative difference falls from a few parts in $10^3$ at the lowest $y$ to a few parts in $10^4$; at $Q=0.01$ it falls by a factor $18$ between $y=3.5$ and $30.5$, against $(30.5/3.5)^{4/3}=17.9$ for the horizon term of eq.~\eqref{eq:ctheta}, while at $Q=0.1$ it levels off at the floor of order $Q^2$. The keyhole term misses $I$ at every $y$, by up to $37\%$.

The anti-Stokes lines of figure~\ref{fig:stokes}(a) are traced in the exact EMD geometry at $Q=0.1$, where $\arg\Zp=45.77^\circ$, as curves of real $\omega(x-x_0)$ on the overtone ray, with $x_0$ the starting point at the boundary or at the horizon. The line from the boundary enters the scaling region at $|\sigma|\simeq3$ at $\arg\sigma\simeq-47^\circ$ and reaches $\sigma=0$ at $-61.0^\circ$, the direction $\frac{5}{11}(\arg\Zp-180^\circ)$ that the final epoch predicts. The line to the horizon leaves $\sigma=0$ at $+20.8^\circ$, the direction $\frac{5}{11}\arg\Zp$, runs through the scaling region at about $+15^\circ$ and converges exponentially to the horizon.

\subsection{Crossover functions and the local scattering problem}
\label{app:local}

The crossover functions are tabulated for $10^{-3}\le s\le80$ on the ray $\arg\ts=-3\pi/4$ ($-5\pi/6$ in four dimensions) as the limit $\varepsilon\to0$ of $R_{\rm loc}/\varepsilon$. For EMD a contour integral at $35$ digits, along an arc outside the unit circle of the $\sigma$-plane, agrees with the tables to $2.4\times10^{-11}$, and integrals along straight rays from $\sigma=0$ into the two valleys agree with them to $3\times10^{-12}$ for EMD and four dimensions and $1.2\times10^{-10}$ for STU. At the complex $\ts_n$ of the exact modes $J$ is evaluated directly rather than interpolated. Evaluated there, the crossover functions follow the momentum-channel spectra of figure~\ref{fig:collapse} to within $0.02$ in $\ln|J|$ at the lowest overtones and a few parts in $10^3$ at the highest, and reproduce the phase constants $\frac34$ and $\frac34+\frac m2$ to a few parts in $10^4$ at the highest overtones.

The local problem~\eqref{eq:local} is integrated in double precision along rays from large $|\sigma|$, where $s|X|\simeq36$, towards a common point at $s|X|\simeq4$, and joined by arcs there. The three solutions are recessive at infinity in the valley $v_0=-\arg\ts/p_\infty$, in the valley $v_0-2\pi/p_\infty$ and in the hill $v_0-\pi/p_\infty$ between them, where $X\sim\sigma^{p_\infty}/p_\infty$ at large $|\sigma|$, and are normalized there including the adiabatic tail of order $\varepsilon^2$, which we exponentiate. Then $R_{\rm loc}$ is the ratio of the Wronskians of the valley solution $v_0$ with the other valley solution and with the hill solution; we call this the sector construction. The rays start no closer to the origin than $|\sigma|=1.6$ for the one-charge models and $3.0$ for the two-charge model, outside the complex singular points. With these choices $R_{\rm loc}$ is independent of the starting depth to $7\times10^{-7}$ at every stored mode, reproduces $\varepsilon J$ for $\varepsilon\to0$ to $10^{-11}$, and agrees to $3\times10^{-7}$ with a $40$-digit implementation and with an independent construction of the sector solutions. Through the $O(\varepsilon^2)$ tail, $R_{\rm loc}$ contains the whole phase of second order in $k$ that the scaling region generates; the integrand $W_k^2\,\dd x$ of that phase equals its double-scaling form at finite charge, since $g_{tt}g_{rr}$ does not depend on the blackening function $f$ in any of the four backgrounds, so that no part of it is lost in the limit.

\begin{figure}[t]
\centering
\includegraphics[width=0.75\linewidth]{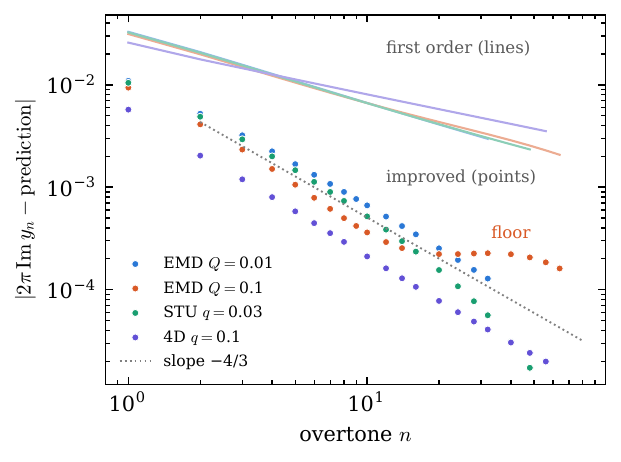}
\caption{Residuals $|2\pi\im y_n-\text{prediction}|$ of the exact momentum-channel modes. Lines: first-order condition~\eqref{eq:QCds} with its boundary term; points: improved condition~\eqref{eq:improved}. The dotted line has the slope $-\frac43$ of the horizon term~\eqref{eq:ctheta}; the EMD spectrum at $Q=0.1$ levels off at the floor of order $Q^2$.}
\label{fig:residuals}
\end{figure}

The local resummation reduces the residuals of the first-order condition by an order of magnitude or more (figure~\ref{fig:residuals}). What remains has two identifiable sources. At small $s$ it follows the term $c_\vartheta\,\omega^{-\vartheta}$ that the next term of the intermediate-epoch clock produces, the horizon term of section~\ref{sec:single}, with
\begin{equation}
\begin{aligned}
c_\vartheta&=\frac{(3/2)^{4/3}\,\Gamma(\frac53)}{28\pi\,\Gamma(\frac43)}\,e^{-i\pi/6}\,,&\qquad &D=5\,,\ \ \vartheta=\tfrac43\,,\\
c_\vartheta&=\frac{3\,\Gamma(\frac34)}{40\pi\,\Gamma(\frac14)}\,e^{-i\pi/4}\,,&&D=4\,,\ \ \vartheta=\tfrac32\,,
\end{aligned}
\label{eq:ctheta}
\end{equation}
derived in the next paragraph. At larger $s$ the corrections of order $Q^2$ to the double-scaling limit, $q^3$ in four dimensions, leave a floor. The collapse of the residuals supports this origin: divided by $c_\vartheta\omega^{-4/3}$, which scales as $Q^2$ at fixed $s$, the residuals of different charges fall on one function of $s$.

The coefficient $c_\vartheta$ of eq.~\eqref{eq:ctheta} follows from the next term of the Schwarzschild-AdS clock near its singularity. The transverse clock of the five-dimensional brane with unit horizon radius is $\ell_\perp=[3(x-x_s)]^{1/3}-\frac{3}{70}[3(x-x_s)]^{5/3}+\dots$, and that of the four-dimensional brane $\ell_\perp=2[2(x-x_s)]^{1/4}-\frac{2}{35}[2(x-x_s)]^{7/4}+\dots$. Inserting both terms in the transform~\eqref{eq:hankel} and expanding the logarithm of eq.~\eqref{eq:QC} gives a correction $c_\vartheta\,\omega^{-\vartheta}$ to $y_n$ with $\vartheta=2(1-a)$, that is $\frac43$ and $\frac32$, and the coefficients of eq.~\eqref{eq:ctheta}; in the double-scaling limit the same term appears at small $s$, where the intermediate epoch dominates.

The residuals of figure~\ref{fig:residuals} quantify the gain of the improved condition. Over the five-dimensional spectra of the figure it reduces the residuals of the first-order condition by a median factor between $10$ and $16$. In four dimensions at $n=56$ it leaves $1.7\times10^{-5}$ to $3.3\times10^{-5}$ for $q$ between $0.03$ and $0.3$, against $3.3\times10^{-3}$ to $3.5\times10^{-3}$ at first order. The ratio of the remaining residual to the imaginary part of the horizon term~\eqref{eq:ctheta} is $0.84$ to $0.95$ for the EMD spectrum at $Q=0.01$ and $n\ge6$, and $0.83$ to $1.00$ for the four-dimensional spectrum at $q=0.1$, where it reaches $1.00$ at $n=56$; at larger charge the floor contributes as well. The mass channel was tested at $n=32$ in eight spectra. There the first-order condition misses $2\pi\im y_n$ by $1.5\times10^{-4}$ (EMD) and $2.2\times10^{-4}$ (STU) at charge $0.03$, by $5.0\times10^{-4}$ and $9.6\times10^{-4}$ at $0.1$, and by $5.4\times10^{-4}$ and $1.15\times10^{-3}$ at $0.3$; it misses by $4.4\times10^{-4}$ for the four-dimensional brane at $q=0.3$, and by $5.1\times10^{-4}$ for EMD at $Q=0.1$ with $m=\frac18$. The phase constant $\frac34+\frac m2$ is reproduced to between $3\times10^{-5}$ and $1.5\times10^{-4}$.

The floor of the improved condition is a correction of order $Q^2$ at fixed $s$, $q^3$ in four dimensions; for EMD at $Q=0.1$ it is about $2\times10^{-4}$ in $2\pi\im y_n$. Divided by $c_\vartheta\omega^{-4/3}$, the EMD residuals in $2\pi\im y_n$ at $Q=0.01$ and $0.03$ agree as functions of $s$ to $0.7\%$, those at $0.03$ and $0.1$ to $2\%$, and those at $Q=0.3$ deviate by at most $9\%$.

The holographic conditions test the boundary term of eq.~\eqref{eq:QC}. Spectra with $\chi=0$ and $\pi$ for the EMD brane at $Q=0.1$, and with $\chi=0$ for the four-dimensional brane at $q=0.1$, were computed and compared with eq.~\eqref{eq:improved}, which for these conditions has no term of first order in $k/\omega_n$. Their residuals in $2\pi\im y_n$ differ from those at $\chi=-\pi/2$ by at most $15\%$ at $n=8$ and coincide at the highest computed modes, where the floor of order $Q^2$ ($q^3$ in four dimensions) dominates. Omitting the boundary term at $\chi=-\pi/2$ instead raises the residual at $n=32$ by a factor of $10$ for EMD and $50$ in four dimensions.

\subsection{Thimbles and the Stokes-line criterion}
\label{app:thimble}

Near a caught point $\sigma_c$, where $X'\simeq K(\sigma-\sigma_c)^\beta$, the steepest-descent path through $\sigma_c$ consists of two legs on which $X-X_c$, with $X_c=X(\sigma_c)$, runs from zero to infinity in the direction $-\arg\ts$, on sheets of $(X-X_c)^\nu$ that differ by $e^{2\pi i\nu}$, $\nu=1/(1+\beta)$. Inverting the local expansion of $X$ gives $\sigma-\sigma_c=\big((1+\beta)(X-X_c)/K\big)^\nu\big[1+\sum_{j\ge1}d_j(X-X_c)^{j\nu}\big]$, and the integral over the two legs gives
\begin{equation}
J_{\sigma_c}(\ts)=C\,e^{-\ts X(\sigma_c)}\,\ts^{-\nu}\Big[1+\sum_{j\ge1}c_j\,s^{-j\nu}\Big]\,,
\label{eq:thimbleseries}
\end{equation}
on the overtone ray, with $s=|\ts|$, $|C|$ of eq.~\eqref{eq:thimbleamp} and $c_j$ proportional to $d_j\,\Gamma(1+(j+1)\nu)/\Gamma(1+\nu)$. The phase of $C$ is fixed by the directions in which the legs leave $\sigma_c$: for EMD $\arg C=\frac{25\pi}{28}$, and $c_1=1.054\,e^{25\pi i/28}$, $c_2=0.989\,e^{-3\pi i/14}$; for STU, whose $X$ is a function of $\sigma^2$, $c_1=0.686\,e^{5\pi i/6}$ and $c_2=0$. The series is asymptotic. At $s=5$ the modulus of the STU thimble is $18\%$ smaller than that of the leading term and $1.9\%$ larger than the series through $c_1$; at $s\simeq58$ the series through $c_3$ reproduces the computed thimble $J_\Gamma+J_{\rm key}$ to $2\times10^{-4}$ in both models, and through $c_4$ to $6\times10^{-5}$ (EMD) and $1.3\times10^{-5}$ (STU). The fits of table~\ref{tab:amplitudes} use this series through second to fourth order over $6<s<60$; their spread over the windows and orders is the quoted uncertainty. For the mass channel the clock contributes $\mathcal T'\simeq K_m(\sigma-\sigma_c)^{\gamma_m}$ and the same steps give $\nu_m=\nu(1+\gamma_m)$ and $|C_m|$ of eq.~\eqref{eq:thimbleamp}.

\begin{table}[t]
\centering\footnotesize
\begin{tabular}{@{}lcccccc@{}}
\toprule
 & \multicolumn{3}{c}{momentum channel} & \multicolumn{3}{c}{mass channel}\\
\cmidrule(lr){2-4}\cmidrule(l){5-7}
background & $\nu$ & $|C|$ predicted & $|C|$ fitted & $\nu_m$ & $|C_m|$ predicted & $|C_m|$ fitted\\
\midrule
EMD & $\frac57$ & $1.48673$ & $1.4867\pm0.0012$ & $\frac{17}{21}$ & $1.06833$ & $1.0683\pm0.0003$\\
STU & $\frac23$ & $1.62621$ & $1.6265\pm0.0006$ & $\frac79$ & $1.19860$ & $1.1987\pm0.0002$\\
family, $\beta=0.3$ & $\frac{10}{13}$ & $1.27725$ & $1.2769\pm0.0008$ & & &\\
family, $\beta=0.6$ & $\frac58$ & $1.71364$ & $1.7136\pm0.0013$ & & &\\
family, $\beta=0.7$ & $\frac{10}{17}$ & $1.76285$ & $1.7626\pm0.0008$ & & &\\
family, $\beta=0.8$ & $\frac59$ & $1.78423$ & $1.7842\pm0.0001$ & & &\\
two charges, $\lambda=1$ & $\frac12$ & $\sqrt\pi$ & $1.77245$ & $\frac23$ & $1.47751$ & $1.47751$\\
two charges, $\lambda=0.5$ & $\frac23$ & $2.2998$ & $2.2994$ & $\frac79$ & $1.3454$ & $1.3456$\\
two charges, $\lambda=0.2$ & $\frac23$ & $2.2907$ & $2.2905$ & $\frac79$ & $1.1518$ & $1.1511$\\
two charges, $\lambda=0.05$ & $\frac23$ & $2.7255$ & $2.7254$ & $\frac79$ & $1.0265$ & $1.0265$\\
\bottomrule
\end{tabular}
\caption{Amplitude of the thimble of the caught point, eq.~\eqref{eq:thimbleamp}, against fits of the computed crossover functions on the overtone ray. One charge: $J_\Gamma+J_{\rm key}$ fitted with the local series~\eqref{eq:thimbleseries} over $6<s<60$; the uncertainty is the spread over windows and truncation orders. Two charges: the growing thimble of the zero of $H_1$, fitted where it dominates ($80\le s\le800$, depending on $\lambda$); the fits reproduce the growth rates $-\re z=\mathcal A(\lambda)/\sqrt2$ to $10^{-5}$. The family is that of eq.~\eqref{eq:family}; at $\beta=0.8$ the thimble grows.}
\label{tab:amplitudes}
\end{table}

\begin{table}[t]
\centering\footnotesize
\begin{tabular}{@{}lccccc@{}}
\toprule
\multicolumn{6}{@{}l}{\emph{family $X'=\sigma^{2-2\beta}(1+\sigma^2)^\beta$, $c=\sigma$}}\\
$\beta$ & leg angle & $\sigma=-i$ caught & $\re z$ & overshoot, $\Gamma$ & overshoot, keyhole\\
\midrule
$0.2$ & $-86.5^\circ$ & no & $0.306$ & $0.0045$ & $0.0045$\\
$0.3$ & $-93.8^\circ$ & yes & $0.306$ & $0.018$ & $0.015$\\
$0.4$ (EMD) & $-102.3^\circ$ & yes & $0.283$ & $0.053$ & $0.012$\\
$0.5$ (STU) & $-112.5^\circ$ & yes & $0.236$ & $0.143$ & $0.011$\\
$0.6$ & $-125.0^\circ$ & yes & $0.163$ & $0.414$ & $0.012$\\
$0.7$ & $-140.6^\circ$ & yes & $0.062$ & $2.03$ & $0.023$\\
$0.8$ & $-160.7^\circ$ & yes & $-0.071$ & \multicolumn{2}{c}{growing thimble}\\
\midrule
\multicolumn{6}{@{}l}{\emph{rotated family, eq.~\eqref{eq:rotfamily}: angle $\gamma$ at which the catch of the point switches}}\\
$\beta$ & point & angle rule & Stokes line & \multicolumn{2}{c}{measured bracket}\\
\midrule
$0.2$ & $\sigma_a$ & $3.462^\circ$ & $4.45894^\circ$ & \multicolumn{2}{c}{$4.45892^\circ$--$4.45896^\circ$}\\
\bottomrule
\end{tabular}
\caption{Tests of the Stokes-line criterion of section~\ref{sec:branch}. Upper block: the leg angle is the direction $-225^\circ/(3-2\beta)$ in which the lower leg of the keyhole leaves $\sigma=0$ for $\arg\ts=-3\pi/4$; for $\beta<\frac14$ the lower leg of the keyhole passes $\sigma=-i$ on the near side and the point is not caught ($J_\Gamma=-J_{\rm key}$ to $2\times10^{-12}$); for $\beta>\frac14$ it is caught, and the thimble grows for $\beta>\frac34$. The overshoots are those of $a_{\rm eff}$ in the momentum channel on the overtone ray. Lower block: the catch measured by bisection in $\gamma$, against the Stokes line of the point and against the angle rule (the direction in which the lower leg leaves $\sigma=0$ passes through the point).}
\label{tab:stokes}
\end{table}

The family~\eqref{eq:family} tests the criterion of section~\ref{sec:branch} as $\beta$ varies (table~\ref{tab:stokes}). For $\beta<\frac14$ the decomposition of $J_\Gamma$ contains no thimble of $\sigma=-i$ to $2\times10^{-12}$ over $0.005\le s\le80$; for $\frac14<\beta<\frac34$ the thimble is present with the predicted amplitude (table~\ref{tab:amplitudes}); at $\beta=0.8$ it grows, and $|J_\Gamma|$ rises from $0.65$ at $s=10$ to $2.41$ at $s=30$. In this family the Stokes line of $\sigma=-i$ and the direction in which the lower leg of the keyhole leaves $\sigma=0$ change sides at the same $\beta=\frac14$, so that the criterion reduces to an angle rule. The rotated family
\begin{equation}
X'(\sigma)=\sigma^{2-2\beta}\Big[\big(1+e^{2i\gamma}\sigma^2\big)\big(1+e^{-2i\gamma}\sigma^2\big)\Big]^{\beta/2}\,,\qquad c=\sigma\,,
\label{eq:rotfamily}
\end{equation}
has its complex singular points at $\pm ie^{\pm i\gamma}$, of which $\sigma_a=-ie^{i\gamma}$ and $-ie^{-i\gamma}$ lie near $-i$; at each of them $X'\propto(\sigma-\sigma_c)^{\beta/2}$, so that $\beta/2$ takes the place of $\beta$ in eq.~\eqref{eq:thimbleamp}. There the two rules separate. For $\sigma_a$ at $\beta=0.2$, the angle $\gamma$ at which its catch switches, measured by bisection to the bracket $4.45892^\circ$--$4.45896^\circ$, contains the Stokes-line value $4.45894^\circ$, while the angle rule puts the switch at $3.462^\circ$ (table~\ref{tab:stokes}). Between the two values the angle rule fails visibly: at $\gamma=4^\circ$ it would predict a caught point with a thimble of relative size $0.45$ at $s=1$, while $|J_\Gamma+J_{\rm key}|$ is $2\times10^{-12}$.

\subsection{The scalar local problem}
\label{app:scalar}

In the double-scaling limit the massless scalar obeys the scaling-region equation of Hartnoll and Zhiboedov~\cite{Hartnoll:2026vhu}, $\sigma^{-1}(\sigma\Phi')'+(\hat k^2+\hat\omega^2X'^2)\Phi=0$ with $\hat\omega=\kappa\omega=i\ts/2$ and $\hat k=\kappa_\ell k$. With $\Phi=(\sigma X')^{-1/2}u$ it takes the Liouville form
\begin{equation}
\frac{\dd^2u}{\dd X^2}+\big(\hat\omega^2-V\big)u=0\,,\qquad V=\frac{2\sigma(\Lambda'+\sigma\Lambda'')-(1+\sigma\Lambda')^2}{4\sigma^2X'^2}-\frac{\hat k^2}{X'^2}\,,\qquad\Lambda=\ln X'\,,
\label{eq:liouville}
\end{equation}
which for a single Kasner epoch, $X'=\sigma^{p-1}$, reduces to $V=-1/4X^2$ at $\hat k=0$. We solve it with the sector construction of appendix~\ref{app:local}, writing $u=A\,e^{-i\hat\omega X}+B\,e^{i\hat\omega X}$, and define the reflection coefficient $R_s$ of the singular region as the ratio of the two amplitudes of the solution that is recessive in the boundary-side valley, continued to the horizon side. For a single epoch $R_s=-2i$, the value behind the scalar quantization condition of Hartnoll and Zhiboedov, and the quantity entering their estimator is $G(s)=\partial_{\hat k^2}\ln R_s$, computed as a central difference in $\hat k^2$. At the exact modes the local theory evaluates $D_n=-\kappa_\ell^2G/(2i\Zp+\kappa\,\partial_{\hat\omega}\ln R_s)$, which includes the frequency dependence of $R_s$; the continuum estimator~\eqref{eq:alphaHZ} uses $G$ alone.

Two contours enter table~\ref{tab:scalarbudget}. On the physical contour $R_s$ uses the valley solutions of the physical sheet. For the keyhole term the second valley solution is replaced by the solution recessive at the end of the lower steepest-descent leg from $\sigma=0$, which lies on the sheet continued around $\sigma=-i$ ($-123^\circ$ for EMD); it is brought to the matching point between $\sigma=0$ and $\sigma=-i$, in the homotopy class of the keyhole leg. Decomposing the physical valley solution as $\mathcal N$ times the keyhole solution plus a multiple of the solution associated with $\sigma=-i$ splits $R_s$ into $\mathcal N R_{\rm key}$ and the scattering $R_{-i}$ by the caught point. The keyhole term in its own normalization drops the whole thimble of $\sigma=-i$, while $\mathcal N R_{\rm key}$ drops only $R_{-i}$; the estimator is invariant under rescalings independent of $\hat k^2$, so that the two differ only through the $\hat k^2$-dependence of $\mathcal N$, which is why table~\ref{tab:scalarbudget} gives both. At large $s$ an extrapolation of $|R_{-i}\,e^{\ts X(-i)}|$ gives $0.866$, against the value $2\cos(5\pi/14)=0.8678$ of the Bessel connection formula at the branch point.

The rays start at $s|X|=400$, and a scan of starting depths puts the error of the stored $G$ at $4$ to $7\times10^{-5}$. Two independent implementations of the scalar problem agree to $6\times10^{-5}$ in $\alpha_n$. The final-epoch coefficient of $G=g_0/s+g_1s^{-10/11}+\dots$ is $g_1=8.30181-7.19356\,i$, from three methods, and fits of $G-g_1s^{-10/11}$ by $g_0/s$ and the first one, two or three of the powers $s^{-20/11}$, $s^{-2}$ and $s^{-21/11}$, on windows from $s=20$, $30$ or $40$ to $80$, give $g_0\simeq-6.04+6.04\,i$; windows from $s=10$ leave residuals above $10^{-3}$ and are not used. Over these fits the overshoot of $\alpha_{\rm na}$ above $\frac{10}{11}$ on $3\le s\le45$ lies between $0.0136$ and $0.0145$. Our exponents at $Q=0.2$ agree with the curve that Hartnoll and Zhiboedov show for $Q=0.202$~\cite{Hartnoll:2026vhu}, read from the vector graphics of their figure, to $2\times10^{-3}$, about half of which is the difference in $Q$.

\section{Two-charge spectra}
\label{app:twocharge}

At $\lambda=1$ and $q_2=0.1$ the exact zero lies at $Z_*-\Zp=-i\delta=-0.0175224\,i$, against $\kappa X(-i)=-0.0175682\,i$ in the double-scaling limit, and $Z_*=0.716967+0.767876\,i$. The improved condition~\eqref{eq:improved}, with the crossover function of eq.~\eqref{eq:airy} and the exact position~\eqref{eq:delta} substituted for the double-scaling one, reproduces the momentum-channel modes $6\le n\le48$ to $7\times10^{-4}$ in $2\pi\im y_n$ and $4\times10^{-4}$ in $\re y_n$, and the modes $n\ge10$ at $q_2=0.3$ to $2\times10^{-3}$. Without the substitution the residuals at $q_2=0.3$ grow linearly in $n$ and reach $0.16$ at $n=32$. In the mass channel at $q_2=0.1$ the substitution reduces the residual of the first-order condition at $n=40$ from $-7\times10^{-3}$ to $5\times10^{-4}$. At $\lambda=0.2$ the residuals lie between $3\times10^{-4}$ ($q_2=0.1$) and $8\times10^{-3}$ ($q_2=0.3$); divided by the square of the charge they give the same function of $s$ at both charges to $20\%$, as a correction of order $q_2^2$ to the double-scaling limit should. Near a growing caught point the expansion parameter of eq.~\eqref{eq:improved} is $\varepsilon|C|s^{-\nu}$ rather than $\varepsilon$: for $\varepsilon=0.072$ at $\lambda=1$, $R_{\rm loc}/\varepsilon J_k-1$ is $0.26\%$ at $s=6$ and $0.12\%$ at $s=15$, against $0.27\%$ and $0.11\%$ for the square of this parameter.

The decomposition of section~\ref{sec:zero} integrates each thimble along its steepest path for $0.005\le\lambda\le0.99$. For $\lambda<0.1353$ the values of $\im z$ for $+i\sqrt\lambda$, $-i\sqrt\lambda$, $+i$ and $-i$ are ordered as $-\mathcal A<\mathcal A<\mathcal B-\mathcal A<\mathcal B+\mathcal A$ in units of $1/\sqrt2$, with $\mathcal B$ the real distance in $X$ between the zeros of $H_1$ and $H_2$, so that $-i\sqrt\lambda$ shares no Stokes line with another zero. As $\lambda\to0$ the region $\sigma\sim\sqrt\lambda$ becomes independent of $\lambda$: with $\sigma=\sqrt\lambda\,\zeta$, $X\simeq\lambda X_{\rm in}(\zeta)$ and $X_{\rm in}'=(1+\zeta^2)^{1/2}$, whose singular points $\zeta=\pm i$, with $X_{\rm in}(\pm i)=\pm i\pi/4$, share no Stokes line on any sheet. There $\Gamma$ joins, through $|\zeta|>1$, the one-charge legs, arriving at $\arg\zeta=-112.5^\circ$ and $67.5^\circ$ on the sheet $X_{\rm in}\simeq\zeta^2/2$. Along it $\int e^{-\lambda\ts X_{\rm in}}\dd\zeta$, divided by $e^{-\lambda\ts X_{\rm in}(-i)}(\lambda s)^{-2/3}$, tends to the thimble amplitude $1.6262\,i$ of $\nu=\frac23$ and $|K|=\sqrt2$, and is $1.6262\,e^{0.502\pi i}$ at $\lambda s=80$. The zero of $H_1$ thus remains caught as $\lambda\to0$, with the growth rate $\mathcal A/\sqrt2\simeq(\pi/4\sqrt2)\lambda$.

At $\lambda=0.05$ and $q_2=0.3$ the momentum-channel modes up to $n=80$, where $s=60$, follow the first-order condition with the two-charge crossover function to $6\times10^{-3}$ in $2\pi\im y_n$ for $n\ge20$ and to $6\times10^{-4}$ at $n=80$; a re-solve with larger truncation changes them by at most $7\times10^{-6}$. Their $2\pi\im y_n$ has a minimum at $n=50.9$ and then rises, whereas the first-order prediction of the one-charge brane keeps decreasing and misses the last mode by $0.93$; the departure from the one-charge spectrum, from $0.054$ at $n=1$ to $0.93$ at $n=80$, is reproduced by the difference of the two first-order predictions to $1.1\times10^{-3}$. The growing thimble alone reproduces $|J_k|$ to $4.5\%$ at $s=40$ and $2.3\%$ at $s=60$. The estimate $|\Zp|/2\pi\kappa\lambda$ of the turnaround is $26.9$ here, $6.9$ for $\lambda=0.2$ at $q_2=0.3$, and $6.4$ and $1.6$ for $\lambda=1$ at $q_2=0.1$ and $0.3$; the observed minima lie at $1.7$ to $2.1$ times these values. For $\lambda=0.2$ at $q_2=0.1$ the estimate is $30.5$, and that spectrum, which ends at $n=40$, has not yet turned.

\begin{table}[t]
\centering\footnotesize
\begin{tabular}{@{}llccccc@{}}
\toprule
field & channel & $\lambda$ & $q_2$ & modes & $2T\im t^*_n-1$ & $-4\delta T$\\
\midrule
Dirac & $k=\pi T/4$ & $1$ & $0.1$ & $47,48$ & $-0.02230$ & $-0.02231$\\
Dirac & $k=\pi T/4$ & $1$ & $0.3$ & $31,32$ & $-0.08573$ & $-0.08568$\\
Dirac & $k=\pi T/4$, $\chi=0$ & $1$ & $0.3$ & $31,32$ & $-0.08569$ & $-0.08568$\\
Dirac & $k=\pi T$ & $1$ & $0.3$ & $31,32$ & $-0.08559$ & $-0.08568$\\
Dirac & $k=\pi T/4$ & $1$ & $0.9$ & $29,30$ & $-0.23865$ & $-0.23860$\\
Dirac & $k=\pi T/4$ & $0.2$ & $0.3$ & $39,40$ & $-0.02315$ & $-0.02358$\\
Dirac & $m=\frac14$ & $1$ & $0.1$ & $39,40$ & $-0.02173$ & $-0.02231$\\
Dirac & $m=\frac14$ & $0.2$ & $0.3$ & $31,32$ & $-0.02045$ & $-0.02358$\\
scalar & $k=0$ & $1$ & $0.1$ & $46,47$ & $-0.02360$ & $-0.02231$\\
scalar & $k=0$ & $1$ & $0.3$ & $39,40$ & $-0.08583$ & $-0.08568$\\
scalar & $k=0$ & $1$ & $0.9$ & $29,30$ & $-0.23871$ & $-0.23860$\\
scalar & $k=0$ & $0.5$ & $0.3$ & $39,40$ & $-0.05141$ & $-0.05248$\\
scalar & $k=0$ & $0.2$ & $0.3$ & $49,50$ & $-0.02485$ & $-0.02358$\\
\midrule
Dirac & $k=\pi T/4$ & $0$ & $0.3$ & $40,48$ & $+0.00004$ & $0$\\
scalar & $k=0$ & $0$ & $0.3$ & $39,40$ & $-0.00018$ & $0$\\
\bottomrule
\end{tabular}
\caption{Boundary time read from the overtone spacing, eq.~\eqref{eq:tstarreading}, at the two highest computed modes, against the prediction $2T\im t^*-1=-4\delta T$ of eq.~\eqref{eq:tstar}, with $\delta$ from eq.~\eqref{eq:deltagen}. The lower block is the one-charge control ($\lambda=0$), where the spacing is set by $t_c=2\Zp$ and the prediction is zero. Unless indicated the Dirac momentum channel uses $\chi=-\pi/2$.}
\label{tab:tstar}
\end{table}

The boundary time is read from neighbouring modes as
\begin{equation}
t^*_n=\frac{2\pi(n_2-n_1)}{\omega_{n_2}-\omega_{n_1}}\Big(1-\frac{i\nu}{2\pi\bar n}\Big)\,,\qquad\bar n=\tfrac12(n_1+n_2)\,,
\label{eq:tstarreading}
\end{equation}
where the last factor removes the logarithmic term of eq.~\eqref{eq:spacing}, with $\nu=\frac12$ for the momentum channel at $\lambda=1$, $\frac23$ for the mass channel at $\lambda=1$ and the momentum channel at $\lambda=0.2$, $\frac79$ for the mass channel at $\lambda=0.2$, and $\nu=0$ for the scalar. Table~\ref{tab:tstar} lists the readings at the highest computed modes. A reading that uses $\ln|\omega_n|$ or $\ln\omega_n$ instead of the labels in the logarithmic correction changes the momentum-channel entries at $\lambda=1$ by at most $6\times10^{-5}$. In the momentum channel at $\lambda=1$ the spacing at $\bar n=47.5$ and $q_2=0.1$ is $1.012228+0.009656\,i$, against $1.012210+0.009687\,i$ from eq.~\eqref{eq:spacing} and $1-0.0011\,i$ for a tower of the intermediate epoch; in the mass channel at $\bar n=39.5$ it is $1.01181+0.00846\,i$, against $1.01222+0.00866\,i$ and $1-0.0054\,i$ for the final epoch.

The slower readings have identified causes. In the mass channel at $\lambda=0.2$, self-consistent solutions of the first-order condition give $2T\im t^*_n-1=-0.02059$ from $n=31$ and $32$, against $-0.02045$ from the exact modes and $-0.02358$ for the mirror, so that the offset is the subleading content of the first-order condition at these $s$, not a failure of it. For the scalar, the reflection by the singularity, absent for the massless fermion, decays relative to that of the mirror only as $e^{-2\delta\re\omega}$, and the zero of $H_2$ at $\lambda=0.5$ decays relative to that of $H_1$ only as $e^{-0.04s}$; the scalar reading at $\lambda=0.5$ has levelled off $2\%$ from the prediction. In the one-charge controls the readings converge to $t_c$, at distances of $7\times10^{-5}$ (Dirac) and $3\times10^{-4}$ (scalar).

In the labelling of the concurrent work~\cite{Oh:2026qcm}, which orders the charges decreasingly, $t_c$ and $t^*$ are the optical times $T_3$ and $T_2$. For $(q_1,q_2)=(\frac12,2)$ the tortoise integral~\eqref{eq:deltagen} and the contour integral for $\Zp$ give $t^*=0.9588164+1.1947240\,i$ and $t_c-t^*=0.2862369\,i$, as quoted there.

\section{Robustness of the parameter fits}
\label{app:fits-inversion}

The improved fits of table~\ref{tab:inversion} minimize the residuals of eq.~\eqref{eq:improved} in $2\pi y_n$, real and imaginary parts with equal weights, over $\kappa$, $\varepsilon$ and a complex $c_\vartheta$, by Gauss--Newton iteration from several starting points. The windows are $n_{\min}\in\{4,6,10,16\}$ and $n_{\max}\in\{32,48,64\}$, with $n_{\max}\le56$ in four dimensions and $n_{\max}\le48$ at charge $0.03$; the quoted values use $n_{\min}=6$ and the largest $n_{\max}$, which leaves $13$ to $16$ modes and rms residuals between $10^{-6}$ and $10^{-4}$. The fitted $c_\vartheta$ is $(0.013$--$0.016)-(0.008$--$0.009)\,i$ in five dimensions at charges $0.03$ and $0.1$ and $0.005-0.005\,i$ in four, $91$ to $94\%$ of the prediction~\eqref{eq:ctheta} in modulus at charge $0.03$. At $Q,q=0.01$ the modes $n\le32$ cover only $s\le0.18$, where $\kappa$ and $\varepsilon$ are nearly degenerate; the fit gives $\delta\kappa/\kappa=+0.3$ to $0.4\%$, an implied charge of $0.01002$, and $c_\vartheta$ at $98$ to $99\%$ of the prediction with its phase within $0.2^\circ$.

The first-order fits use all modes from $n=3$ and the logarithm of eq.~\eqref{eq:QCds}. Their $\delta\kappa/\kappa$ depends on the window by up to $14$ percentage points and on the relative weight of the phase residuals by up to $21$; in four dimensions they fail when the window lies on one side of the crossover, at $q=0.03$ ($s\le0.26$) and $q=0.6$ ($s\ge4.6$). Table~\ref{tab:robust} separates the sources of the gain of the improved fits: with the same window and the term $c_\vartheta\omega^{-\vartheta}$ added, the first-order condition still misses $\kappa$ by $0.6$ to $3.1\%$ in five dimensions and by $7$ to $32\%$ in four, so that the gain comes from the resummation of the local scattering. Fixing $c_\vartheta$ to its prediction roughly doubles the bias in five dimensions and raises the rms residuals by factors $4$ to $11$ at the charges of table~\ref{tab:robust}, and by $1.4$ for EMD at $Q=0.3$. Fitting $\Zp$ as well recovers it to $2\times10^{-6}$ and changes $\kappa$ by at most $0.07\%$ at charge $0.1$ and $0.9\%$ at charge $0.03$.

\begin{table}[t]
\centering\footnotesize
\begin{tabular}{@{}lcccc@{}}
\toprule
 & \multicolumn{4}{c}{$\delta\kappa/\kappa$ (\%)}\\
\cmidrule(l){2-5}
spectrum & improved & $c_\vartheta$ fixed & $\Zp$ free & first order, same window\\
\midrule
EMD, $Q=0.03$ & $-0.11\pm0.06$ & $-0.23\pm0.09$ & $+0.74$ & $+3.1\pm2.0$\\
EMD, $Q=0.1$ & $-0.22\pm0.10$ & $-0.43\pm0.12$ & $-0.28$ & $+1.8\pm1.0$\\
STU, $q=0.03$ & $-0.09\pm0.05$ & $-0.17\pm0.06$ & $+0.41$ & $+2.1\pm1.5$\\
STU, $q=0.1$ & $-0.26\pm0.05$ & $-0.37\pm0.06$ & $-0.25$ & $+0.6\pm0.7$\\
4D, $q=0.03$ & $-0.07\pm0.06$ & $-0.02\pm0.87$ & $+0.28$ & $+32\pm24$\\
4D, $q=0.1$ & $-0.02\pm0.03$ & $-0.15\pm0.11$ & $-0.09$ & $+7.0\pm2.2$\\
\bottomrule
\end{tabular}
\caption{Robustness of the inversion of table~\ref{tab:inversion} at small charge. ``Improved'' repeats table~\ref{tab:inversion}. ``$c_\vartheta$ fixed'' sets the coefficient of the horizon term to its prediction, eq.~\eqref{eq:ctheta}. ``$\Zp$ free'' fits the optical distance to the singularity as well; it returns $\Zp$ to $2\times10^{-6}$ in relative terms. ``First order, same window'' fits eq.~\eqref{eq:QCds}, with the term $c_\vartheta\omega^{-\vartheta}$ added, to the same modes as the improved fit.}
\label{tab:robust}
\end{table}

\bibliographystyle{JHEP}
\bibliography{reference}

\end{document}